\documentclass[aps,prd,twocolumn,nofootinbib,superscriptaddress,floatfix]{revtex4-2}

\usepackage[utf8]{inputenc}
\usepackage[T1]{fontenc}
\usepackage{microtype} % Micro-adjustment of typings
\usepackage{empheq}
\allowdisplaybreaks

\usepackage{dsfont}
\usepackage{mathtools,amssymb,amsmath}
\usepackage{euscript}
\DeclareSymbolFontAlphabet{\mathbb}{AMSb}
\usepackage{bm} % bold math
\usepackage[bb=libus, scr=boondoxo]{mathalpha}
\usepackage{braket}
\usepackage{slashed}
\usepackage[dvipsnames]{xcolor}
\usepackage{tcolorbox}
\usepackage{graphicx}
\usepackage{enumitem}
\usepackage[colorlinks=true,linkcolor=blue,citecolor=purple,urlcolor=blue,linktocpage=true]{hyperref}
\usepackage{accents}
\usepackage{physics}
\usepackage{tikz}
\usetikzlibrary{decorations.pathmorphing,arrows.meta,calc}
\usepackage[a]{esvect}

\renewcommand{\vec}[1]{{\mathbf{#1}}}

\newcommand{\be}{\begin{equation}}
\newcommand{\ee}{\end{equation}}
\newcommand{\bea}{\begin{eqnarray}}
\newcommand{\eea}{\end{eqnarray}}
\newcommand{\bee}{\begin{equation} \begin{aligned}}
\newcommand{\eee}{ \end{aligned} \end{equation}}

\newcommand{\cO}{\mathcal{O}}

\newcommand{\rd}{\mathrm{d}} 
\renewcommand{\bar}{\overline}
\graphicspath{figures/}
\definecolor{ArcCol}{RGB}{40,110,50}
\definecolor{PhysCol}{RGB}{0,90,180}
\definecolor{IRCol}{RGB}{180,60,60}

\begin{document}

\title{Massive Vacuum Fluctuations and Low-Frequency Metric Noise}

\author{Niayesh Afshordi}
\email{nafshordi@perimeterinstitute.ca}
\affiliation{Perimeter Institute for Theoretical Physics, Waterloo, Ontario, N2L 2Y5, Canada}
\affiliation{Department of Physics and Astronomy, University of Waterloo, Waterloo, Ontario, N2L 3G1, Canada}

\author{Laurent Freidel}
\email{lfreidel@perimeterinstitute.ca}
\affiliation{Perimeter Institute for Theoretical Physics, Waterloo, Ontario, N2L 2Y5, Canada}

\author{Gero von Gersdorff}
\email{gersdorff@puc-rio.br}
\affiliation{Department of Physics, Pontifıcia Universidade Catolica do Rio de Janeiro, Rua Marques de Sao Vicente 225, 22451-900, Rio de Janeiro, Brazil}

\author{Robin Oberfrank}
\email{roberfrank@perimeterinstitute.ca}
\affiliation{Perimeter Institute for Theoretical Physics, Waterloo, Ontario, N2L 2Y5, Canada}
\affiliation{Department of Physics and Astronomy, University of Waterloo, Waterloo, Ontario, N2L 3G1, Canada}

\begin{abstract}
	We study the effect of stress–energy fluctuations of a free massive quantum field on the time delay of a null ray, which serves as a simple noise model of a Michelson interferometer. The gauge-invariant spectral density of the time-delay vacuum fluctuations vanishes below twice the Compton frequency of the massive particle, placing the onset of this noise at  high interferometer frequencies. We show that at fixed frequency and arm length, increasing the mass reduces the spectrum, and we also derive the high-frequency mass corrections and late-time correlator. A contour deformation isolates a component previously identified with low-frequency noise. We find that this contribution is cancelled below the mass threshold resulting in the interferometer’s insensitivity to high-energy quantum fluctuations. 
    Our analysis establishes that the noise spectral density behaves like the mean-square displacement of a particle undergoing a random walk, but for gauge-invariant observables, the noise does not accumulate with the path length in a Lorentz-invariant vacuum. 
\end{abstract}

\maketitle

%========================================================

\tableofcontents

\section{Introduction}

 Quantum fields couple to the spacetime metric through Einstein's equation. In the semiclassical limit, only the expectation value of their stress-energy tensor enters, and its divergence leads to the well-known cosmological constant problem \cite{Straumann:2002tv,Weinberg:1988cp}. By Lorentz invariance, this expectation value is proportional to the metric, and can thus be absorbed into the cosmological constant. However, the stress-energy tensor also fluctuates around its expectation value, and these fluctuations are not captured by the semiclassical limit \cite{Calzetta:1993qe,Martin:2000dda,Hu:2008rga,Kuo:1993if,Ford:2007gb,Jaekel:1993nn}. They are described by a correlator which cannot be absorbed by tuning the vacuum energy and they source fluctuations of the spacetime metric. The question we focus on is how these metric fluctuations can be probed through a gauge-invariant observable.

Length fluctuations of laser interferometers have been proposed as such an observable \cite{Amelino-Camelia:1999vks,Hogan:2010zs,Verlinde:2019xfb, Parikh:2020fhy}, since the time delay of light along an interferometer arm is sensitive to fluctuations of the spacetime metric. In effective field theory (EFT), quantum corrections to such an observable are expected to be suppressed by powers of the Planck length. The EFT treatment of the noise spectrum of the interferometer time delay agrees with this expectation, as computed for the graviton vacuum in \cite{Carney:2024wnp} and, in a previous work by two of the authors, for the metric fluctuations induced by the stress-energy of a massless scalar field \cite{Freidel:2026hed}.
Moreover, several recent works have  explored the impact of gravitational fluctuations on the definition and properties of spacetime observables in perturbative quantum gravity
\cite{Cintia:2026rdg,Cheung:2026euf,Karydas:2026wsl}. 

The observable would be phenomenologically relevant if the fluctuations left a remnant at low energies. One such possibility is that spacetime fluctuations add up along the arm like a random walk, such that the length fluctuations scale as the geometric mean of the Planck length and the arm length \cite{Amelino-Camelia:1999vks, Hogan:2010zs, Gubitosi:2026lts}. The same scaling has been conjectured to arise from the entanglement entropy of a causal diamond in \cite{Verlinde:2019xfb}. There have been, and there currently are, experimental efforts to measure such effects in table-top interferometers \cite{Holometer:2016ipr,Vermeulen:2024vgl,Patra:2024eke}. 

How does the backreaction from massive fields enter the interferometer observable compared to the massless one \cite{Freidel:2026hed}? In earlier works, one of the authors of this manuscript proposed that the metric fluctuations induced by massive fields are enhanced in the infrared and grow with the fifth power of the mass \cite{Afshordi:2015iza,Afshordi:2017scc}, which brings the noise close to the one observed in LIGO \cite{Afshordi:2019xbz}. The two lines of work, on the EFT calculation for massless fields \cite{Freidel:2026hed} and on the massive enhancement of the metric fluctuations, approach the same question from different angles, and this work is a joint effort to understand this problem more deeply. We combine the time-delay observable with the vacuum stress-energy correlations of a massive scalar field, and ask how the mass changes the noise in interferometers and whether the infrared contribution is part of the physical noise spectrum. 

The paper is organized as follows. In Sec.~\ref{sec:photon_delay}, we review the time-delay observable and express its power spectrum in terms of the metric correlation function. We then compute the metric fluctuations induced by a massive scalar field and the resulting power spectrum in Sec.~\ref{sec:massive_psd}. In Sec.~\ref{sec:continuation}, we apply Cauchy's theorem to the analytic continuation of the stress-energy correlator and relate the physical spectrum to the infrared contribution. Finally, Sec.~\ref{sec:random_walk} compares the time delay with a standard random walk argument. Technical details are relegated to appendices.

\paragraph*{Conventions and notation.} We work in four-dimensional spacetime with metric signature $(-+++)$ and natural units $\hbar=c=1$. We use perturbation theory over Minkowski spacetime with expansion parameter $\kappa^2=32\pi\ell_P^2$, where $\ell_P$ is the Planck length. Spacetime indices are denoted by $a,b,c,\ldots$ and spatial vectors by bold letters such as $\vec p$. Our Fourier convention is $h_{ab}(x)=\int\frac{\rd^4p}{(2\pi)^4}\,e^{-ip\cdot x}\,\tilde h_{ab}(p)$, and all power spectral densities are symmetrized and two-sided.

\section{Fluctuations of photon time delay}
\label{sec:photon_delay}
In this section, we summarize the gauge-invariant formulation of the round-trip photon time delay observable for a single-arm interferometer \cite{Maggiore:2007ulw, Li:2022mvy,Carney:2024wnp,Afshordi:2017scc,Lee:2024oxo, Freidel:2026hed}. The main goal is to separate the part of the model that depends only on the kinematics from the one that uses a choice of dynamics. 

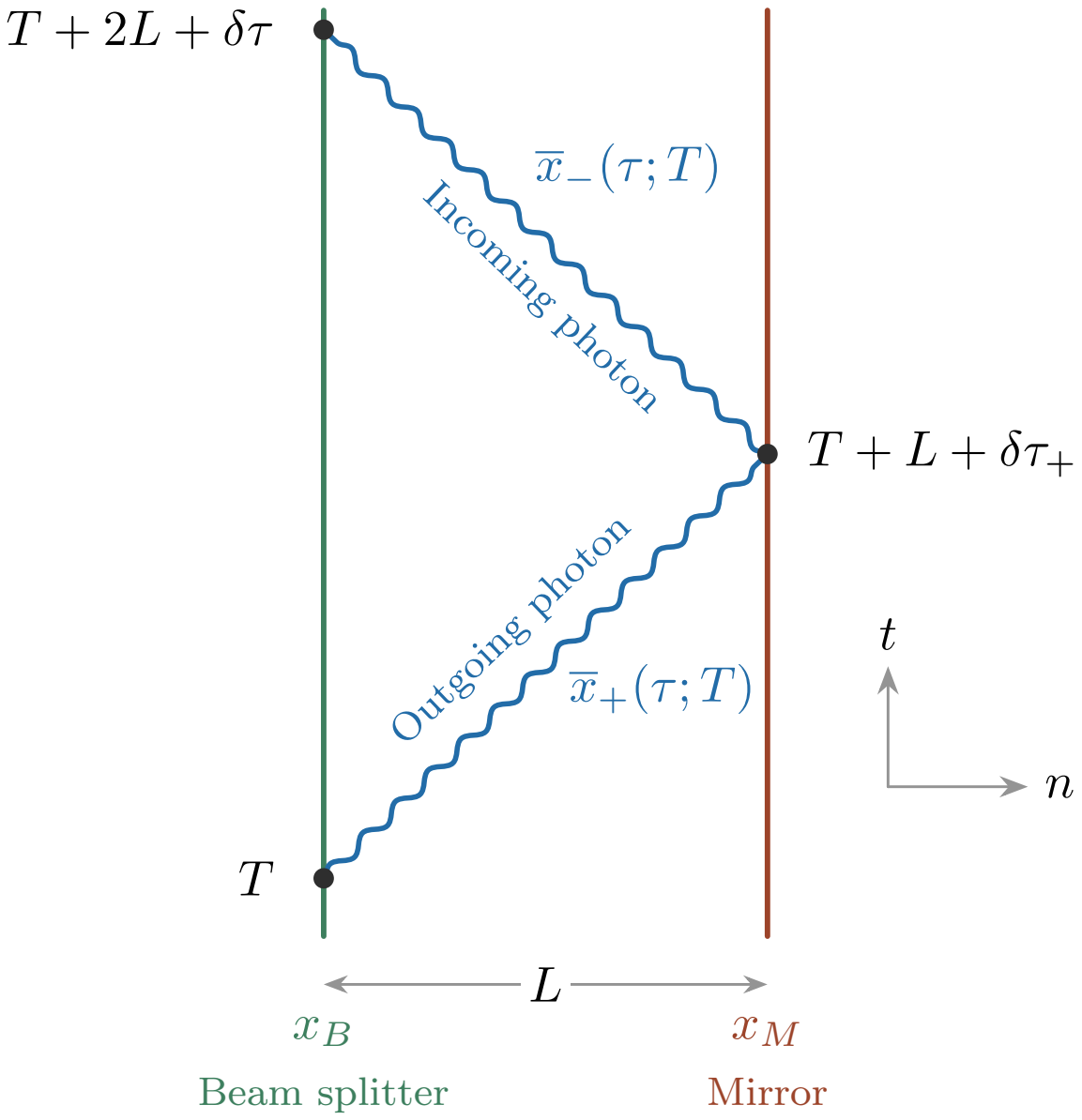
\begin{figure}[!t]
    \centering
    \begin{tikzpicture}[x=0.68cm,y=0.68cm,line cap=round,line join=round]
        \tikzset{
            beamline/.style={line width=1.1pt,ForestGreen!65!black},
            mirrorline/.style={line width=1.1pt,BrickRed!80!black},
            ray/.style={
                line width=1.05pt,
                NavyBlue!85!black,
                decorate,
                decoration={snake,amplitude=0.42mm,segment length=3.2mm}
            },
            vertex/.style={circle,fill=black!82,inner sep=1.45pt},
            guide/.style={line width=0.55pt,black!42},
            lab/.style={font=\normalsize,text=black},
            blab/.style={font=\normalsize,text=ForestGreen!65!black},
            mlab/.style={font=\normalsize,text=BrickRed!80!black},
            rlab/.style={font=\normalsize,text=NavyBlue!85!black},
            bnamelab/.style={font=\footnotesize,text=ForestGreen!65!black},
            mnamelab/.style={font=\footnotesize,text=BrickRed!80!black},
            rnamelab/.style={font=\footnotesize,text=NavyBlue!85!black},
            tlab/.style={font=\normalsize,text=black,inner sep=1pt}
        }

        \coordinate (Bbot) at (0,-0.6);
        \coordinate (Btop) at (0,9.0);
        \coordinate (Mbot) at (4.6,-0.6);
        \coordinate (Mtop) at (4.6,9.0);

        \coordinate (emit) at (0,0);
        \coordinate (hit) at (4.6,4.4);
        \coordinate (ret) at (0,8.8);

        \draw[beamline] (Bbot) -- (Btop);
        \draw[mirrorline] (Mbot) -- (Mtop);

        \draw[ray] (emit) -- (hit);
        \draw[ray] (hit) -- (ret);
        \node[vertex] at (emit) {};
        \node[vertex] at (hit) {};
        \node[vertex] at (ret) {};

        \draw[guide,{Stealth[length=1.7mm]}-{Stealth[length=1.7mm]}]
            (0,-1.1) -- node[lab,fill=white,inner sep=1.5pt] {$L$} (4.6,-1.1);

        \node[blab,below=13pt] at (Bbot) {$x_B$};
        \node[mlab,below=13pt] at (Mbot) {$x_M$};
        \node[bnamelab,below=25pt] at (Bbot) {Beam splitter};
        \node[mnamelab,below=25pt] at (Mbot) {Mirror};

        \node[rlab,anchor=west] at ($(emit)!0.56!(hit)+(-0.20,-0.50)$)
            {$\bar x_+(\tau;T)$};
        \node[rlab,anchor=west] at ($(hit)!0.56!(ret)+(0.00,0.50)$)
            {$\bar x_-(\tau;T)$};
        \path (emit) -- node[rnamelab,sloped,above=3pt,pos=0.50]
            {Outgoing photon} (hit);
        \path (hit) -- node[rnamelab,sloped,below=2pt,pos=0.44]
            {Incoming photon} (ret);

        \node[tlab,anchor=east] at (-0.45,0) {$T$};
        \node[tlab,anchor=west] at (4.95,4.4)
            {$T+L+\delta\tau_+$};
        \node[tlab,anchor=east] at (-0.45,8.8)
            {$T+2L+\delta\tau$};

        \coordinate (O) at (5.85,0.95);
        \draw[-{Stealth[length=2.0mm]},guide]
            (O) -- ++(0,1.25) node[lab,above] {$t$};
        \draw[-{Stealth[length=2.0mm]},guide]
            (O) -- ++(1.45,0) node[lab,right] {$n$};
    \end{tikzpicture}
		\caption{Spacetime diagram of a photon crossing one interferometer arm of
			length $L$ in the $(t,n)$ plane. The straight green and red lines are the
			worldlines of the beam splitter $x_B$ and of the mirror $x_M$. The blue
			wavy lines are the outgoing and incoming null rays $\bar x_\pm(\tau;T)$ of a
			photon emitted at time $T$. The black dots mark its emission, reflection
			and return, and the labels give the perturbed proper times of these
		events, where $\delta\tau$ is the round-trip time delay.}
    \label{fig:interferometer}
\end{figure}

Consider the metric $g_{ab}=\eta_{ab}+h_{ab}$, and let $t^a$ be the four-velocity of the interferometer and $n^a$ a unit vector along an arm of length $L$  
\begin{equation}
	t^2=-1,\qquad n^2=1,\qquad t\cdot n=0,
	\qquad \ell_\pm:=t\pm n
	\label{eqn:arm_kinematics}
\end{equation}
The photon travels along the arm from the beam-splitter ($x_B$) to the mirror ($x_M$) and back as shown in Fig.~\ref{fig:interferometer}. Writing $x_M=x_B+Ln$, a photon emitted at beam-splitter proper time $T$ returns at $T+2L$ in the unperturbed geometry.  We split its trajectory into the outgoing path $\gamma_+(T)$ and the returning path $\gamma_-(T)$.  They are traversed over $T\leq\tau\leq T+L$ and $T+L\leq\tau\leq T+2L$, respectively, with the exact background paths
\begin{equation}
	\begin{aligned}
	\bar x_+(\tau;T)&=x_B+Tt+(\tau-T)\ell_+\\
	\bar x_-(\tau;T)&=x_M+(T+L)t+(\tau-T-L)\ell_-
	\end{aligned}
	\label{eqn:null_paths}
\end{equation}
The metric perturbation shifts the return time to $T+2L+\delta\tau(T)$.  Our first goal is to express this change directly in terms of $h_{ab}$ evaluated along the two background paths.

At linear order, the beam-splitter, mirror, and null-ray perturbations combine into one gauge-invariant quantity.  In momentum space the relevant metric variable is the transverse projection
\begin{equation}
	\tilde h_{\Sigma_n}(p):=\Sigma_n^{ab}(p)\tilde h_{ab}(p),
	\qquad
	\Sigma_n^{ab}:=\frac12\sigma_n^a\sigma_n^b
	\label{eqn:metric_projection}
\end{equation}
where
\begin{equation}
	\sigma_n^a(p):=
	\frac{(p\cdot n)t^a-(p\cdot t)n^a}{p\cdot t},
	\qquad p_a\sigma_n^a=0
	\label{eqn:sigman}
\end{equation}
as shown in \cite{Freidel:2026hed}. Indeed, under a linearized diffeomorphism the gauge transformation of $\tilde h_{ab}$ is proportional to $p_a$ or $p_b$, and therefore drops out because of the property $p_a\sigma_n^a=0$.  This makes \eqref{eqn:metric_projection} gauge invariant. The same fact can be seen from its relation to the tidal curvature,
\begin{equation}
	\widetilde R_{tntn}(p)=(p\cdot t)^2\tilde h_{\Sigma_n}(p)
	\label{eqn:Riemanncontr}
\end{equation}

Thus $\tilde h_{\Sigma_n}$ is the gauge-invariant metric fluctuation sampled by both legs of the optical path.  We normalize the corresponding delay by the arm length,
\begin{equation}
  X(T):=\frac{\delta\tau(T)}{L}
\end{equation}
For an optical carrier of angular frequency $\omega_c$, this can also be written as $X(T)=\delta\phi(T)/(\omega_cL)$ with the optical phase modulation $\delta \phi$ \cite{Maggiore:2007ulw}.  The complete round-trip observable is then the sum of the two line integrals along the paths
\begin{equation}
	X(T)=\frac1L\sum_{\alpha=\pm}\int_{\gamma_\alpha(T)}\rd\tau\,
	h_{\Sigma_n}\!\left(\bar x_\alpha(\tau;T)\right)
	\label{eqn:fractional_delay}
\end{equation}
This equation is our starting point.  It contains two independent ingredients: the metric fluctuation $h_{\Sigma_n}$ and the paths along which it is sampled. To separate them, insert a Fourier mode
\begin{equation}
	h_{\Sigma_n}(x)=\int\frac{\rd^4p}{(2\pi)^4}\,e^{-ip\cdot x}\,\tilde h_{\Sigma_n}(p)
\end{equation}
such that equation \eqref{eqn:fractional_delay} becomes
\begin{equation}
	X(T)=\frac1L\int\frac{\rd^4p}{(2\pi)^4}\,e^{i\omega T}\,
	\mathcal A_L(p)\,\tilde h_{\Sigma_n}(p)
	\label{eqn:delay_fourier}
\end{equation}
where $\omega=p^0=-p\cdot t$, and the amplitude is the Fourier transform of the two background paths,
\begin{equation}
	\mathcal A_L(p):=\sum_{\alpha=\pm}\int_{\gamma_\alpha(0)}\rd\tau\,
	e^{-ip\cdot\bar x_\alpha(\tau;0)}
	\label{eqn:amplitude}
\end{equation}
which can be evaluated as
\begin{equation}
	\mathcal A_L(p)=\,
	e^{-ip\cdot x_B} \bigg[\frac{1-e^{-iL p\cdot\ell_+}}{i p\cdot\ell_+}
		+e^{-iLp\cdot\ell_+}
	\frac{1-e^{-iL p\cdot\ell_-}}{i p\cdot\ell_-} \bigg]
\end{equation}
The first term is the outgoing contribution while the second is the returning contribution, including the phase accumulated between the two legs.

We now consider the power spectrum of time-delay fluctuations. For stationary spatially homogeneous states, define the symmetrized projected metric spectrum by
\begin{equation}
	\begin{aligned}
	&\frac12
	\left\langle
	\left\{\tilde h_{\Sigma_n}(p),\tilde h_{\Sigma_n}(p')\right\}
	\right\rangle
	=(2\pi)^4\delta^{(4)}(p+p')
	\left\langle\tilde h_{\Sigma_n}^2\right\rangle_s(p)
	\end{aligned}
	\label{eqn:metric_spectrum}
\end{equation}
The dimensionless response function is
\begin{equation}
	R_L(p):=\frac{|\mathcal A_L(p)|^2}{L^2}
	\label{eqn:response_compact}
\end{equation}
Writing $\operatorname{sinc}x:=\sin x/x$, this takes the form 
\begin{align}
	R_L(p)&=
	\operatorname{sinc}^2\!\left(\frac{L p\cdot\ell_+}{2}\right)
	+\operatorname{sinc}^2\!\left(\frac{L p\cdot\ell_-}{2}\right)
	\nonumber\\
	&\quad+2\operatorname{sinc}\!\left(\frac{L p\cdot\ell_+}{2}\right)
	\operatorname{sinc}\!\left(\frac{L p\cdot\ell_-}{2}\right)
	\cos(Lp\cdot t)
	\label{eqn:response_explicit}
\end{align}
This function describes how different $p$ fluctuation modes are weighted in the power spectrum. The first two terms are the autocorrelations of the two legs, while the last is their cross-correlation.  We note that no state or gravitational dynamics has entered: $R_L$ is purely kinematical as it contains only the arm geometry and information about the photon propagation.

Inserting \eqref{eqn:metric_spectrum} into the two-point function of the time delay \eqref{eqn:fractional_delay} gives the symmetrized spectrum of $X$,
\begin{equation}
	\boxed{\begin{aligned}
	S_h(\omega)&:=\int\frac{\rd^3\vec p}{(2\pi)^3}\,
	R_L(\omega,\vec p)
	\left\langle\tilde h_{\Sigma_n}^2\right\rangle_s(\omega,\vec p)
	\end{aligned}}
	\label{eqn:PSD}
\end{equation}
At each frequency, $R_L$ selects the Fourier modes sampled by the finite optical path, while $\langle\tilde h_{\Sigma_n}^2\rangle_s$ gives the power carried by those metric modes. The equivalent time-domain quantity is
\begin{equation}
	C(T):=\frac12\langle\{X(T),X(0)\}\rangle
	=\int_{-\infty}^{+\infty}\frac{\rd\omega}{2\pi}\,
	\cos(\omega T)S_h(\omega)
	\label{eqn:Ctau}
\end{equation}
We call $S_h$ the strain noise power spectral density (PSD). Since $\delta\phi=\omega_cLX$, the phase-modulation PSD is $S_{\delta\phi}(\omega)=(\omega_cL)^2S_h(\omega)$.  Our $S_h$ is the even, two-sided PSD, while the corresponding one-sided PSD in ordinary frequency is $2S_h(2\pi f > 0)$.

Here $X$, $C$, $R_L$, and $h_{\Sigma_n}$ are dimensionless, while $\delta\phi$ is a phase measured in radians.  Accordingly, $S_h$ has units $\mathrm{Hz}^{-1}$ and $S_{\delta\phi}$ has units $\mathrm{rad}^2/\mathrm{Hz}$.  Restoring $c$, the round-trip optical path-length fluctuation $\delta L:=c\,\delta\tau=LX$ has the PSD
\begin{equation}
	S_L(\omega):=L^2S_h(\omega)
	\label{eqn:length_PSD}
\end{equation}
in units of $\mathrm{m}^2/\mathrm{Hz}$.  In natural units $S_h$ has the dimension of length and $S_L$ that of length cubed.

\subsection{Metric fluctuations from a massive scalar field}

We now compute the metric fluctuations induced by quantum stress-energy fluctuations of a massive scalar field. Since the expression for the PSD in \eqref{eqn:PSD} separated the kinematics from the dynamics, the main object we need to calculate is the correlator $\langle\tilde h_{\Sigma_n}^2\rangle_s$. Using the linearized Einstein equations, we express the induced metric perturbation in terms of the stress-tensor operator and compute its symmetrized two-point function directly from the corresponding quantum correlator. Related stress-tensor and metric correlators have been studied in the context of stochastic gravity \cite{Calzetta:1993qe,Martin:2000dda,Hu:2008rga}. We restrict our analysis to matter-induced metric fluctuations, excluding intrinsic fluctuations of the initial gravitational quantum state.

Let $\delta T_{ab}:=T_{ab}-\langle T_{ab}\rangle$ and
$\delta\bar T_{ab}:=\delta T_{ab}-\frac12\eta_{ab}\delta T$ denote the stress-energy fluctuations and the trace reverse.  In harmonic
gauge, the linearized Einstein equation is
\begin{equation}
	\Box h_{ab}=-\frac{\kappa^2}{2}\delta\bar T_{ab},
	\qquad \partial^a\bar h_{ab}=0
	\label{eqn:linearized_einstein}
\end{equation}
where $\bar h_{ab}:=h_{ab}-\frac12\eta_{ab}h$ and
$\kappa^2=32\pi\ell_P^2$ in natural units. The retarded
solution\footnote{We expect the existence of a general solution of
	Einstein equations. This retarded solution
	corresponds to a restricted sector of the in-in propagation, which is the quantization of the
classical solution~\cite{Telali:2024wcq}.} of
\eqref{eqn:linearized_einstein} is
\begin{equation}
	h_{ab}(x)=\frac{\kappa^2}{2}\int\rd^4y\,
	G_R(x-y)\delta\bar T_{ab}(y)
	\label{eqn:retarded_solution}
\end{equation}
with
\begin{equation}
	\begin{aligned}
		G_R(x)&=\frac{\theta(x^0)\delta(x^2)}{2\pi}\\
		\widetilde G_R(p)&=\frac{1}{-(p^0-i\epsilon)^2+\vec p^{\,2}},
	\end{aligned}
	\label{eqn:retarded_green}
\end{equation}

The connected, symmetrized stress-tensor noise kernel is defined by
\begin{equation}
    N_{ab,cd}(p):=\int\rd^4x\,e^{ip\cdot x}
    \frac{1}{2}\langle \{\delta T_{ab}(x),
    \delta T_{cd}(0)\}\rangle.
    \label{eqn:stress_noise}
\end{equation}
Lorentz invariance and stress-tensor conservation imply the spin-zero and
spin-two decomposition
\begin{equation}
	N_{ab,cd}(p)=2\pi\left[
	\rho_0(s)P_{ab}P_{cd}+\rho_2(s)\Pi^{(2)}_{ab,cd}\right]
	\label{eqn:TT}
\end{equation}
where $s:=-p^2$ and
\begin{equation}
	\begin{aligned}
	P_{ab}&:=\eta_{ab}-\frac{p_ap_b}{p^2}\\
	\Pi^{(2)}_{ab,cd}&:=\frac12(P_{ac}P_{bd}+P_{ad}P_{bc})
	-\frac13P_{ab}P_{cd}
	\end{aligned}
\end{equation}
This form makes it apparent that energy conservation is satisfied: $p^aN_{ab,cd}=0$.  The non-negative functions $\rho_0$ and $\rho_2$ are the spectral densities of the trace and traceless sectors, respectively \cite{Cappelli:1990yc,Martin:2000dda,Hu:2008rga, Jaekel:1993nn}.

The noise kernel can be related to the  time-ordered
stress-tensor correlator,
\begin{equation}
    N^T_{ab,cd}(p):=\int\rd^4x\,e^{ip\cdot x}
    \langle {\rm T}\left(\delta T_{ab}(x)
    \delta T_{cd}(0)\right)\rangle.
    \label{eqn:timeordered_TT}
\end{equation}
The noise kernel is the real (absorptive) part of the time-ordered correlator,
\begin{equation}
    N_{ab,cd}(p)=\operatorname{Re}N^T_{ab,cd}(p).
    \label{eqn:noise_absorptive}
\end{equation}
To establish this relation, note that in position space the Hermiticity
of the stress tensor makes the symmetrized correlator the real part of the
time-ordered one. In momentum space this gives \eqref{eqn:noise_absorptive},
since $N^T_{ab,cd}(-p)=N^T_{ab,cd}(p)$ in the Lorentz-invariant vacuum.

Using the normalization in \eqref{eqn:TT} and conservation
of the stress tensor, the two spectral densities can
therefore be obtained directly as
\begin{equation}
    \begin{aligned}
    \rho_0(s)&=\frac{1}{18\pi}
    \eta^{ab}\eta^{cd}
    \operatorname{Re}N^T_{ab,cd}(p),\\
    \rho_2(s)&=\frac{1}{10\pi}
    \left(\eta^{ac}\eta^{bd}
    -\frac13\eta^{ab}\eta^{cd}\right)
    \operatorname{Re}N^T_{ab,cd}(p),
    \end{aligned}
    \label{eqn:TT_spectral_projections}
\end{equation}
where we have used that $N^T$ is conserved, so
$P_{ab}$ can be replaced by $\eta_{ab}$ in these
contractions. 

The real part of $N^T$ and hence the spectral densities $\rho_{0,2}$ can  be calculated directly using the cutting rules \cite{Veltman:1994}. These relate the absorptive part of a Feynman diagram to a sum over on-shell intermediate states, replacing cut propagators by positive-energy on-shell delta functions. At one loop, the   correlator has only a two-particle cut, and the spectral densities are obtained by integrating products of stress-tensor matrix elements over the Lorentz-invariant two-body phase space.  The phase-space integral is finite at fixed external momentum and has support only above the two-particle threshold, $s\geq 4m^2$ -- a crucial feature we will return to soon.

An important property of these spectral densities is that they are ultraviolet finite at fixed external momentum at any order in perturbation theory, once the underlying matter stress-tensor   has been renormalized. The main principle at play is that the spectral condition protects the Wightman product, whereas time ordering introduces a new distributional extension problem at coincidence which requires renormalization
\cite{Martin:2000dda,Hollands:2001fb,Frob:2013sxa,karateev2022twopointfunctionsbootstrapapplications}.
This statement holds order by order in a renormalizable theory, 
since the counterterms are local they have no absorptive discontinuity, and therefore they do not contribute to $\rho_0$ or $\rho_2$. 
Thus, the spectral densities are ultraviolet finite at fixed external momentum,
although their Fourier transforms generally exhibit short-distance and
light-cone singularities and must be understood as distributions.

Applying the retarded solution \eqref{eqn:retarded_solution} to both entries
of the noise kernel \eqref{eqn:stress_noise} gives the induced metric
correlator
\begin{equation}
	\left\langle\widetilde h_{ab}\widetilde h_{cd}\right\rangle_s(p)
	=\frac{\kappa^4}{4}\widetilde G_R(p)\widetilde G_R(-p)\,
	\overline N_{ab,cd}(p)
\end{equation}
where the bar denotes trace reversal on both index pairs.  Contracting with
the projection \eqref{eqn:metric_projection} gives
\begin{equation}
	\left\langle\widetilde h_{\Sigma_n}^2\right\rangle_s(p)
	=\frac{\pi\kappa^4}{32}(\sigma_n^2)^2
	\widetilde G_R(p)\widetilde G_R(-p)
	\left[\rho_0(s)+\frac83\rho_2(s)\right]
	\label{eqn:projected_metric_spectrum}
\end{equation}
The spin-zero and spin-two contractions give $(\sigma_n^2)^2/16$ and
$(\sigma_n^2)^2/6$ respectively.  Using the properties of the interferometer frame $(t,n)$ from \eqref{eqn:arm_kinematics} and
\eqref{eqn:sigman}, one has
\begin{equation}
	\sigma_n^2=
	\frac{ (p\cdot\ell_+)(p\cdot\ell_-)}{(p\cdot t)^2}
	\label{eqn:sigman2}
\end{equation}
Substituting the projected metric spectrum \eqref{eqn:projected_metric_spectrum} into the formula for the PSD \eqref{eqn:PSD} gives
\begin{equation}
	\begin{aligned}
	S_h(\omega)&=\frac{\pi\kappa^4}{32}
	\int\frac{\rd^3\vec p}{(2\pi)^3}\,(\sigma_n^2)^2R_L(p)\\
	&\quad\times\widetilde G_R(p)\widetilde G_R(-p)
	\left[\rho_0(s)+\frac83\rho_2(s)\right]
	\end{aligned}
	\label{eqn:PSDmatter}
\end{equation}

\begin{figure}[!htbp]
	\centering
	\includegraphics[width=\columnwidth]{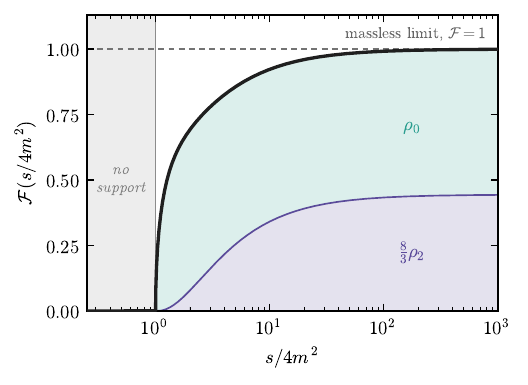}
	\caption{Threshold function \eqref{eqn:threshold_function} plotted as a function of 
	$s/4m^2$ (thick line).  The shaded bands split it into the scalar
	($\rho_0$) and spin-2 ($\frac83\rho_2$) contributions based on
	\eqref{eqn:rho_combination}, normalized by $s^2/320\pi^2$; they tend to
	$5/9$ and $4/9$ at large $s/4m^2$.  The dashed line denotes the massless limit.} \label{fig:threshold_function}
\end{figure}

Up to this point, our considerations have been independent of the loop order,
and also apply to any type of matter field. We now specialize to a real,
minimally coupled scalar field of mass $m$ at leading order in perturbation
theory, i.e., one loop.  The two densities in
\eqref{eqn:TT} are
\cite{Martin:2000dda,Afshordi:2017scc}
\begin{subequations}
	\begin{align}
	\rho_0(s)&=\frac{s^2}{144\pi^2}
	\sqrt{1-\frac{4m^2}{s}}
	\left(\frac12+\frac{m^2}{s}\right)^2
	\Theta(s-4m^2)
	\label{eqn:Ap}\\
	\rho_2(s)&=\frac{s^2}{1920\pi^2}
	\left(1-\frac{4m^2}{s}\right)^{5/2}
	\Theta(s-4m^2)
	\end{align}
	\label{eqn:AB}
\end{subequations}
The step functions show that the massive-field noise kernel has
support only for $s\geq4m^2$, equivalently $p^2\leq-4m^2$.  The pole
at $p^2=0$ is therefore never reached, and the prescription in
\eqref{eqn:retarded_green} gives
$\lim_{\epsilon\to0^+}\widetilde G_R(p)\widetilde G_R(-p)=1/(p^2)^2$ on this
support.
Their combination entering the observable is
\begin{equation}
	\rho_0(s)+\frac83\rho_2(s)
	=\frac{s^2}{320\pi^2}\,\mathcal F\!\left(\frac{s}{4m^2}\right)
	\label{eqn:rho_combination}
\end{equation}
with the dimensionless threshold function
\begin{equation}
	\begin{aligned}
	\mathcal F\!\left(\frac{s}{4m^2}\right)
	&:=\sqrt{1-\frac{4m^2}{s}}
	\left(1-\frac{4m^2}{3s}+\frac{28m^4}{3s^2}\right)\\
	&\quad\times\Theta(s-4m^2)
	\end{aligned}
	\label{eqn:threshold_function}
\end{equation}
which depends on the mass only through the ratio $s/4m^2$. The function is shown in Fig.~\ref{fig:threshold_function}.  It vanishes below the two-particle threshold $s=4m^2$ and then rises to $\mathcal F=1$, the massless value, as $s/4m^2\to\infty$. 

Using \eqref{eqn:rho_combination} and writing $p^a=(\omega,\vec p)$, so that $s=\omega^2-|\vec p|^2$, the PSD is
\begin{equation}
	\boxed{\begin{aligned}
	S_h(\omega)&=\frac{\kappa^4}{10240\pi}
	\int\frac{\rd^3\vec p}{(2\pi)^3}
	(\sigma_n^2)^2R_L(p)\,\mathcal F\!\left(\tfrac{s}{4m^2}\right)
	\end{aligned}}
	\label{eqn:Sh}
\end{equation}
The time-domain correlator $C(T)$ follows from the Fourier transform \eqref{eqn:Ctau}.

\subsection{Massive-field power spectrum}
\label{sec:massive_psd}
The step function in \eqref{eqn:threshold_function} has a direct consequence
for the interferometer PSD.  Since the spectrum is even, we restrict to
positive frequencies.  At fixed $\omega$, the condition
$s=\omega^2-|\vec p|^2\geq4m^2$ restricts the momentum integral in
\eqref{eqn:Sh} to
\begin{equation}
	|\vec p|\leq\sqrt{\omega^2-4m^2}
	\label{eqn:threshold_domain}
\end{equation}
This integration region exists only for $\omega\geq2m$ and thus the physical vacuum spectrum has the sharp threshold
\begin{equation}
	\boxed{S_h(\omega)=0\qquad\text{for}\qquad 0\leq\omega<2m}
	\label{eqn:PSD_threshold}
\end{equation}
Furthermore, since $\mathcal F '(x) >0$ for $x>1$, we get that the massive spectrum is bounded by its massless limit $m \to 0$ 
\begin{equation}
	0 \leq S_h(\omega) \leq S_h(\omega)\big|_{m = 0}
	\label{eqn:Sh_bound}
\end{equation}
Restoring units, this threshold frequency is
\begin{equation}
	f_{\rm th}=\frac{2mc^2}{h}
	\simeq4.8\times10^{23}
	\left(\frac{mc^2}{1\,\mathrm{GeV}}\right)\mathrm{Hz}
	\label{eqn:threshold_frequency}
\end{equation}
Even for a representative neutrino mass $m\simeq0.05\,\mathrm{eV}$, this gives $f_{\rm th}\simeq2.4\times10^{13}\,\mathrm{Hz}$, which is still far above the frequency band of realistic interferometers.  The ordinary vacuum fluctuations of a massive field therefore cannot contribute to low-frequency metric noise. Any subthreshold signal requires physics not contained in the free-vacuum spectral density used here.

Above the threshold, $S_h(\omega)$ has no simple expression in terms of elementary functions. It can nevertheless be expanded close to the threshold and at high frequencies. To compare with the massless spectrum, which was computed exactly in Sec.~IV.B of \cite{Freidel:2026hed}, we use its form for $\omega L\gg1$,
\begin{equation}
	S_h(\omega)\big|_{m=0}\simeq\frac{\kappa^4\omega}{19200\pi^3L^2}
	\Big[1-\frac12\cos(2\omega L)\Big]
	\label{eqn:largeOmega_massless}
\end{equation}
With the mass included, close to the threshold, $\omega \gtrsim 2m$, we find
\begin{equation}
	S_h(\omega)\simeq\frac{\kappa^4}{65536\pi^2L^2}\,
	\frac{(\omega-2m)^2}{m}\,
	\Big[1-\cos(4m L)\Big]
	\label{eqn:nearThreshold}
\end{equation}
as detailed in Appendix \ref{app:near_threshold}.\footnote{If $2mL=n\pi$ the displayed coefficient vanish and higher orders determine the onset.} This form is consistent with the bound established in \eqref{eqn:Sh_bound}: the metric noise is weaker for a massive particle than for a massless one. For $mL\gg1$, the ratio of \eqref{eqn:nearThreshold} to the massless spectrum \eqref{eqn:largeOmega_massless} at the same frequency is of order $(\omega-2m)^2/m^2$, and so there is no enhancement close to the threshold.

At high frequencies, $\omega\gg2m$, we find 
\begin{equation}
	S_h(\omega)\simeq\frac{\kappa^4\omega}{19200\pi^3L^2}
	\Big[1-\delta_m-\frac12\big(1-\tilde\delta_m\big)\cos(2\omega L)\Big]
	\label{eqn:largeOmega}
\end{equation}
with the frequency-dependent mass corrections
\begin{equation}
	\begin{aligned}
	\delta_m&:=\frac{25m^2}{2\omega^2}
	\Big[\ln\frac{2\omega}{m}-\frac32\Big]\\
	\tilde\delta_m&:=\frac{25m^2}{3\omega^2}
	\Big[\ln\frac{2\omega}{m}-\frac76\Big]
	\end{aligned}
	\label{eqn:delta_m}
\end{equation}
as detailed in Appendix \ref{app:high_frequency}.  Both of these corrections are positive $\delta_m, \tilde \delta_m > 0$ for $\omega\gg2m$, and so the mass does not enhance the noise at high frequencies either. Instead, it reduces the spectrum by a relative amount of order $(m^2/\omega^2)\ln(\omega/m)$, and the massive spectrum approaches the massless one, which grows linearly in $\omega$ for high frequencies.

\begin{figure}[!htbp]
	\centering
	\includegraphics[width=\columnwidth]{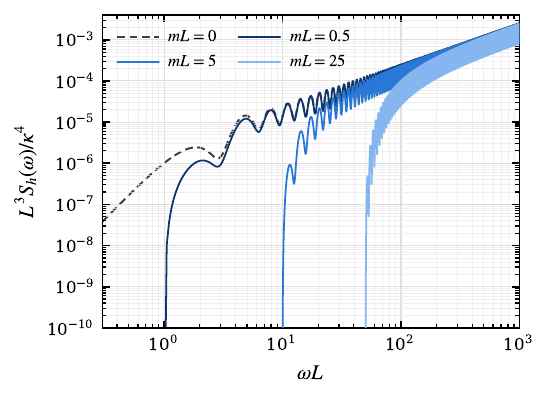}
	\caption{Dimensionless strain PSD $L^3S_h(\omega)/\kappa^4$ as a function of
		$\omega L$ for a massless scalar field (dashed line) and for massive fields
		with $mL=0.5$, $5$ and $25$ (solid lines). Each massive spectrum vanishes
		below its threshold $\omega =2m$ and approaches the massless spectrum at
		high frequencies. These masses are chosen to make the threshold visible,
	while realistic particle masses correspond to much larger values of $mL$.}
	\label{fig:Stilde}
\end{figure}

To confirm the full picture, we evaluate the spatial-momentum integral in \eqref{eqn:Sh} numerically. Fig.~\ref{fig:Stilde} shows the dimensionless expression $L^3S_h(\omega)/\kappa^4$ as a function of $\omega L$, together with the massless spectrum. Each massive spectrum obeys the threshold $\omega = 2m$ and turns on as $(\omega-2m)^2$ above it, following \eqref{eqn:nearThreshold}. The finite-arm response \eqref{eqn:response_explicit} produces the oscillations whose frequency is set by the arm length $L$, and at frequencies $\omega\gg2m$, the massive curves approach the massless spectrum, since the mass has negligible effect in $\mathcal F$ at high frequencies. Overall, the effect of the mass is to remove the low-frequency part of the spectrum.

\subsection{Analytic continuation and UV-sensitivity}
\label{sec:continuation}

The threshold $\omega = 2m$ in \eqref{eqn:PSD_threshold} is an exact physical statement about the spectrum.  However, earlier work found low-frequency noise from massive fields by deforming the frequency integral in the time-domain correlation function \eqref{eqn:Ctau} into the complex plane \cite{Afshordi:2015iza,Afshordi:2017scc}.  In this section, we make the analytic structure behind this deformation explicit, and show how it is consistent with the existence of the threshold.

\begin{figure}[!htbp]
\centering
\resizebox{\columnwidth}{!}{%
\begin{tikzpicture}[line cap=round, line join=round, >=Latex, font=\large]
\def\Rarc{4.45}
\def\Yarc{4.45}
\def\gap{0.40}
\def\pth{1.15}
\def\mth{2.75}

\definecolor{CutCol}{RGB}{255,100,200}
\definecolor{AxisCol}{gray}{0.5}
\definecolor{PoleCol}{RGB}{20,140,90}
\definecolor{PtCol}{gray}{0.1}

\tikzset{
	branchcut/.style={
		thick,
		decorate,
		decoration={snake, amplitude=0.55mm, segment length=3mm}
	}
}

\draw[->, AxisCol] (-4.75,0) -- (4.95,0)
	node[below right] {$\Re\,\omega$};
\draw[->, AxisCol] (0,-5.05) -- (0,5.15)
	node[above right] {$\Im\,\omega$};

\draw[line width=1.5pt, ArcCol] (-\Rarc,\gap)
	arc[start angle=180, end angle=0, x radius=\Rarc, y radius=\Yarc];
\draw[line width=1.5pt, ArcCol] (\Rarc,-\gap)
	arc[start angle=0, end angle=-180, x radius=\Rarc, y radius=\Yarc];
\node[ArcCol] at (-1.15,3.75) {$\Gamma_+$};
\node[ArcCol] at (-1.15,-3.85) {$\Gamma_-$};

\draw[branchcut, CutCol] (-4.45,0) -- (-\mth,0);
\draw[branchcut, CutCol] (-\pth,0) -- (\pth,0);
\draw[branchcut, CutCol] (\mth,0) -- (4.45,0);

\draw[line width=1.5pt, PhysCol] (-\Rarc,\gap) -- (-\mth,\gap)
	node[pos=0.50, above] {$\mathcal C_{\rm phys}^L$};
\draw[line width=1.5pt, PhysCol] (-\mth,-\gap) -- (-\Rarc,-\gap);
\draw[line width=1.5pt, PhysCol] (\mth,\gap) -- (\Rarc,\gap)
	node[pos=0.50, above] {$\mathcal C_{\rm phys}^R$};
\draw[line width=1.5pt, PhysCol] (\Rarc,-\gap) -- (\mth,-\gap);
\draw[line width=1.5pt, PhysCol] (-\mth,\gap)
	arc[start angle=90, end angle=-90, radius=\gap];
\draw[line width=1.5pt, PhysCol] (\mth,-\gap)
	arc[start angle=-90, end angle=-270, radius=\gap];

\draw[line width=1.5pt, IRCol] (-\pth,\gap) -- (\pth,\gap)
	node[pos=0.50, above=2pt, fill=white, inner sep=1.5pt] {$\mathcal C_{\rm IR}$};
\draw[line width=1.5pt, IRCol] (\pth,-\gap) -- (-\pth,-\gap);
\draw[line width=1.5pt, IRCol] (-\pth,\gap)
	arc[start angle=90, end angle=270, radius=\gap];
\draw[line width=1.5pt, IRCol] (\pth,-\gap)
	arc[start angle=-90, end angle=90, radius=\gap];

\fill[PtCol] (-\mth,0) circle (1.5pt);
\fill[PtCol] (-\pth,0) circle (1.5pt);
\fill[PtCol] (\pth,0) circle (1.5pt);
\fill[PtCol] (\mth,0) circle (1.5pt);
\fill[PoleCol] (0,0) circle (2.2pt);
\node[anchor=base, PtCol, font=\normalsize] at (-\mth,-\gap-0.58)
	{$\omega=-\sqrt{|\vec p|^2+4m^2}$};
\node[anchor=base, PtCol, font=\normalsize] at (\mth,-\gap-0.58)
	{$\omega=\sqrt{|\vec p|^2+4m^2}$};
\node[above, PtCol, font=\normalsize] at (-\pth-0.2,\gap+0.10) {$\omega=-|\vec p|$};
\node[above, PtCol, font=\normalsize] at (\pth+0.2,\gap+0.10) {$\omega=|\vec p|$};
\node[anchor=base, PoleCol, font=\normalsize, fill=white, inner sep=1.5pt]
	at (0,-\gap-0.58) {$\omega=0$};

\draw[->, line width=1.5pt, ArcCol]
	({\Rarc*cos(84)},{\gap+\Yarc*sin(84)})
	arc[start angle=84, end angle=96, x radius=\Rarc, y radius=\Yarc];
\draw[->, line width=1.5pt, ArcCol]
	({\Rarc*cos(-96)},{-\gap+\Yarc*sin(-96)})
	arc[start angle=-96, end angle=-84, x radius=\Rarc, y radius=\Yarc];
\draw[->, line width=1.5pt, PhysCol] (3.70,\gap) -- (4.08,\gap);
\draw[->, line width=1.5pt, PhysCol] (4.08,-\gap) -- (3.70,-\gap);
\draw[->, line width=1.5pt, PhysCol] (-4.08,\gap) -- (-3.70,\gap);
\draw[->, line width=1.5pt, PhysCol] (-3.70,-\gap) -- (-4.08,-\gap);
\draw[->, line width=1.5pt, IRCol] (-0.38,\gap) -- (0.08,\gap);
\draw[->, line width=1.5pt, IRCol] (0.08,-\gap) -- (-0.38,-\gap);
\end{tikzpicture}
}
\caption{Analytic structure of $\mathcal S_{\mathbb C}$ and integration
	contours in the complex $\omega$ plane at fixed $\vec p$.  The wavy lines are
	the branch cuts, which end at the branch points marked by black dots.  The
	physical cuts start at $\omega=\pm\sqrt{|\vec p|^2+4m^2}$ and extend outward
	along the real axis, while the IR cut connects $-|\vec p|$ to $|\vec p|$.  The
	green dot at $\omega=0$ marks the fourth-order pole of $(\sigma_n^2)^2$, which
	lies on the IR cut.  The blue keyholes $\mathcal C_{\rm phys}^{L}$ and
	$\mathcal C_{\rm phys}^{R}$ wrap the physical cuts and are joined by the large
	green arcs $\Gamma_\pm$ into the outer closed contour, while the red contour
	$\mathcal C_{\rm IR}$ encloses the IR cut and the pole.}
\label{fig:omega_contour}
\end{figure}
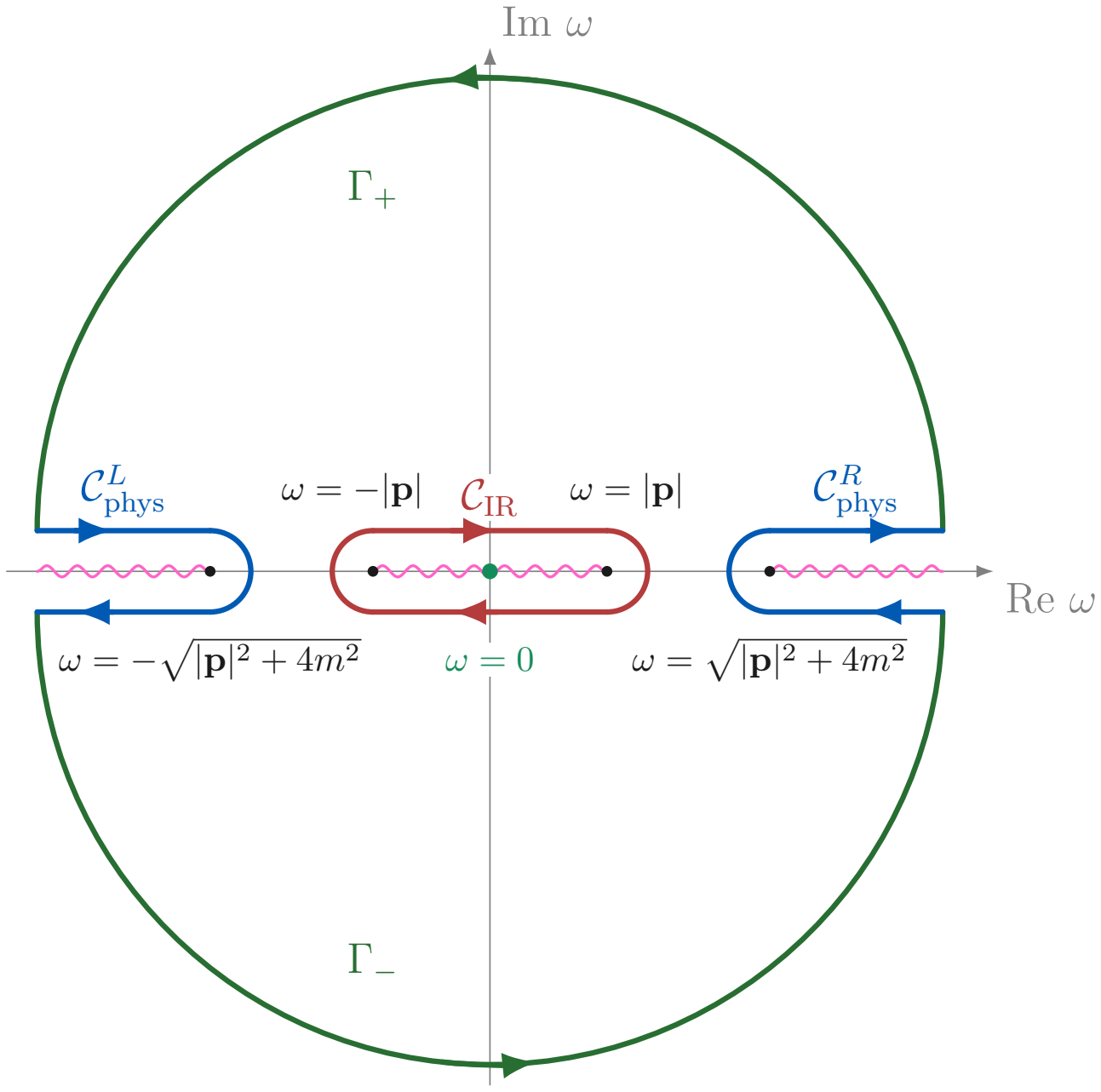

Let us write the PSD \eqref{eqn:Sh} as
\begin{equation}
	S_h(\omega)=
	\int\frac{\rd^3\vec p}{(2\pi)^3}\,\mathcal S(\omega,\vec p)
	\label{eqn:Shresolved}
\end{equation}
with the momentum-resolved spectrum
\begin{equation}
	\mathcal S(\omega,\vec p)
	:=\frac{\kappa^4}{10240\pi}(\sigma_n^2)^2R_L(p)\,\mathcal F\!\left(\tfrac{s}{4m^2}\right)
	\label{eqn:S_momentum}
\end{equation}
On the real axis, the step function in $\mathcal F$ from \eqref{eqn:threshold_function} restricts $\mathcal S$ to $s\geq4m^2$.  Without the step function, $\mathcal F$ is analytic in $\omega$ away from its branch points and poles, and it defines the continuation of $\mathcal S$ into the complex $\omega$ plane. More precisely, we define the analytic continuation of $\mathcal F$ as
\begin{equation}
	\mathcal F_{\mathbb C}\!\left(\frac{s}{4m^2}\right)
	:=\sqrt{1-\frac{4m^2}{s}}
	\left(1-\frac{4m^2}{3s}+\frac{28m^4}{3s^2}\right),\,
	s\in\mathbb C
	\label{eqn:threshold_function_C}
\end{equation}
This also defines the continued momentum-resolved spectrum
\begin{equation}
	\mathcal S_\mathbb{C}(\omega,\vec p)
	:=\frac{\kappa^4}{10240\pi}(\sigma_n^2)^2R_L(p)\,\mathcal F_\mathbb{C}\!\left(\tfrac{s}{4m^2}\right), \, \omega\in\mathbb C
	\label{eqn:S_momentum_C}
\end{equation}
The response $R_L$ from \eqref{eqn:response_explicit} is analytic, so all singularities come from $\mathcal F_\mathbb{C}$ and $(\sigma_n^2)^2$. The square root in $\mathcal F_\mathbb{C}$ has branch points at $s = 0$ and $s=4m^2$, that is, at
\begin{equation}
	\omega=\pm|\vec p|
	\qquad
	\omega=\pm\sqrt{|\vec p|^2+4m^2}
	\label{eqn:contour_branch_points}
\end{equation}
as shown in Fig.~\ref{fig:omega_contour}. We call them infrared (IR) and physical branch points respectively. At $s=0$, $\mathcal F_\mathbb{C}$ is also singular and behaves as $s^{-5/2}$, while $(\sigma_n^2)^2\propto\omega^{-4}$ further inserts a pole at $\omega=0$. All of these lie at $|\omega|\leq|\vec p|$, and we refer to them as IR singularities.  The continuation is fixed by the choice of cuts.  We place the physical cuts on $|\omega|\geq\sqrt{|\vec p|^2+4m^2}$, where $\mathcal S$ has support on the real axis, and a single IR cut on $|\omega|\leq|\vec p|$, which contains all infrared singularities.  The square root in \eqref{eqn:threshold_function_C} is positive just above each cut, at $\omega+i\epsilon$.

The analytic structure allows us to define contours whose integrals are controlled by these branch points and poles as well as by the behavior at infinity.
We consider the two closed contours shown in
Fig.~\ref{fig:omega_contour}. They are composed of three parts:
\begin{itemize}
	\item $\color{PhysCol}\mathcal C_{\rm phys}:=\mathcal C_{\rm phys}^L\cup \mathcal C_{\rm phys}^R$ are open keyholes that wrap the physical cuts and, as we will see shortly, correspond to the earlier analysis $S_h$ from \eqref{eqn:Sh};
	\item $\color{ArcCol}\Gamma:=\Gamma_+\cup\Gamma_-$ are large arcs that join them at large $|\omega|$ to form the first, outer closed contour;
	\item $\color{IRCol}\mathcal C_{\rm IR}$ is the second, inner closed contour, which wraps the IR cut.
\end{itemize}
The integrand $\cos(\omega T)\,\mathcal S_{\mathbb C}$ is analytic in the region between the closed contours $\mathcal C_{\rm phys}\cup\Gamma$ and $\mathcal C_{\rm IR}$, so they can be smoothly deformed into each other. Note that these contours in the complex $\omega$ plane are taken at fixed spatial momentum $\vec p$. 

With the orientations of Fig.~\ref{fig:omega_contour}, Cauchy's theorem applies at fixed momentum $\vec p$,
\begin{equation}
	\Big(\int_{\mathcal C_{\rm phys}}+\int_{\Gamma}+\oint_{\mathcal C_{\rm IR}}\Big)
	\rd\omega\cos(\omega T)\,\mathcal S_{\mathbb C}(\omega,\vec p)=0
	\label{eqn:cauchy_omega}
\end{equation}
where each term is finite. We now discuss these contributions.

\subsubsection{Physical contour $\mathcal C_{\rm phys}$}
Let us first consider the $\mathcal C_{\rm phys}$ contour. We will show that it reproduces the real-axis frequency integral $C(T)$ so that this contour carries the physical spectrum $S_h$. Recall that $\omega = \pm \sqrt{|\vec p|^2 + 4m^2}$ are branch points corresponding to the $s = 4m^2$ threshold. The keyholes together compute the discontinuity of $\mathcal S_{\mathbb C}$ across the physical cuts,
\begin{equation}
	\int_{\mathcal C_{\rm phys}}\!\!\rd\omega\cos(\omega T)\,
	\mathcal S_{\mathbb C}
	=\int_{s\geq4m^2}\!\!\rd\omega\cos(\omega T)
	\operatorname{Disc}\mathcal S_{\mathbb C}
	\label{eqn:Cphys_disc}
\end{equation}
where the discontinuity at real $\omega$ is
\begin{equation}
	\begin{aligned}
	\operatorname{Disc}\mathcal S_{\mathbb C}
	&:=\lim_{\epsilon\to0^+}\big[\mathcal S_{\mathbb C}(\omega+i\epsilon,\vec p)
	-\mathcal S_{\mathbb C}(\omega-i\epsilon,\vec p)\big]\\
	&\phantom{:}=2\,\mathcal S(\omega,\vec p)\,,\qquad s\geq4m^2
	\end{aligned}
	\label{eqn:Disc_definition}
\end{equation}
The factor of two reflects the sign change of the square root in $\mathcal F_\mathbb{C}$ across the physical cuts. Since $\mathcal S$ vanishes for $s<4m^2$, \eqref{eqn:Cphys_disc} is simply the real-axis frequency integral at fixed $\vec p$, so that
\begin{equation}
	\begin{aligned}
	C(T)&=\frac12\int\frac{\rd^3\vec p}{(2\pi)^3}\int_{\mathcal C_{\rm phys}}
	\frac{\rd\omega}{2\pi}\cos(\omega T)\,
	\mathcal S_{\mathbb C}(\omega,\vec p)
	\end{aligned}
\end{equation}
In other words, the integral on the $\mathcal C_{\rm phys}$ contour is the physical correlator rewritten as a contour integral. It contains no new information beyond $S_h$.

\subsubsection{Infrared contour $\mathcal C_{\rm IR}$}

\begin{figure}[!htbp]
	\centering
	\includegraphics[width=\columnwidth]{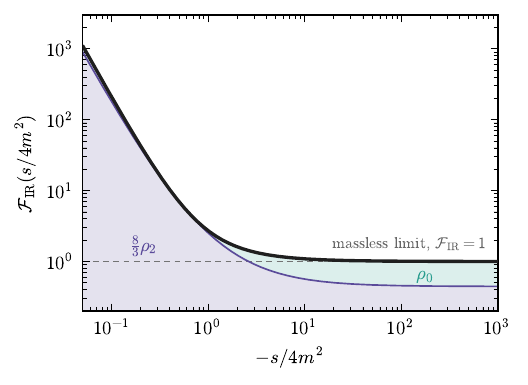}
	\caption{IR threshold function \eqref{eqn:threshold_function_IR} versus
		$-s/4m^2$ (thick line).  The scalar ($\rho_0$) and spin-2
		($\frac83\rho_2$) contributions are shaded.  It grows without bound
		toward the light cone $s\to0$ and approaches the massless limit (dashed
	line) at large $-s/4m^2$.}
	\label{fig:threshold_function_IR}
\end{figure}

Next, we consider the $\mathcal C_{\rm IR}$ contour. It encloses three singularities. At the IR branch points $\omega=\pm|\vec p|$, where $s=0$, $\mathcal F_\mathbb{C}$ diverges as $(\omega-|\vec p|)^{-5/2}(\omega+|\vec p|)^{-5/2}$, and at $\omega=0$, $(\sigma_n^2)^2$ has a fourth-order pole. The contour stays away from all three, so its integral is finite at fixed $\vec p$. When we shrink it onto the IR cut, the small semicircles around $\omega=\pm|\vec p|$ diverge as their radius goes to zero, and these divergences cancel those of the straight segments. The poles at $\omega=0$ only leaves contact terms proportional to $\delta(\omega)$ and $\delta''(\omega)$. The closed contour is therefore equivalent to the real integral
\begin{equation}
	\oint_{\mathcal C_{\rm IR}}\!\rd\omega\cos(\omega T)\,
	\mathcal S_{\mathbb C}
	=\int_{-|\vec p|}^{|\vec p|}\!\rd\omega\cos(\omega T)
	\operatorname{Disc}\mathcal S_{\mathbb C}
	\label{eqn:CIR_FP}
\end{equation}
where the right-hand side is understood by analytic continuation in the exponents of the singularities at $\omega=\pm|\vec p|$ and $\omega=0$~\cite{Gelfand:1964gf}\footnote{The contour integral, the Hadamard finite part and the analytic continuation give the same value here~\cite{Galapon:2016fp,Galapon:2023rl}.}.
By the same sign change of the square root, the discontinuity \eqref{eqn:Disc_definition} now taken across the IR cut is twice the boundary value of $\mathcal S_{\mathbb C}$ just above the cut. On the IR cut $s<0$, so the argument of the square root in $\mathcal F_{\mathbb C}$ is positive and this boundary value is real. It defines the IR threshold function
\begin{equation}
	\mathcal F_{\rm IR}\!\left(\frac{s}{4m^2}\right)
	:=\sqrt{1-\frac{4m^2}{s}}
	\left(1-\frac{4m^2}{3s}+\frac{28m^4}{3s^2}\right)
	\Theta(-s)
	\label{eqn:threshold_function_IR}
\end{equation}
with the positive square root, shown in Fig.~\ref{fig:threshold_function_IR}. In contrast to $\mathcal F$, which is non-zero only for timelike momenta above the threshold, $\mathcal F_{\rm IR}$ has support on spacelike momenta $s<0$ and grows monotonically toward $s\to0^-$. The IR momentum-resolved spectrum is then
\begin{equation}
	\mathcal S_{\rm IR}(\omega,\vec p)
	:=\frac{\kappa^4}{10240\pi}(\sigma_n^2)^2R_L(p)\,\mathcal F_{\rm IR}\!\left(\tfrac{s}{4m^2}\right)
	\label{eqn:S_momentum_IR}
\end{equation}
and $\operatorname{Disc}\mathcal S_{\mathbb C}=2\,\mathcal S_{\rm IR}$.

The $\vec p$ integral for the IR contour needs more care than the physical one due to a UV divergence. We use the parametrization $\rd^3\vec p=|\vec p|^2\rd|\vec p|\,\rd\Omega_{\vec p}$ and focus on the angular integration with respect to the measure $\rd\Omega_{\vec p}$. When $|\vec p|L\gg1$, we obtain that the angular average of $(\sigma_n^2)^2R_L$ grows quadratically in $|\vec p|$,
\begin{equation}
	\int\frac{\rd\Omega_{\vec p}}{4\pi}\,
	\big[\sigma_n^2(\omega,\vec p)\big]^2R_L(\omega,\vec p)
	\simeq
	\frac{4|\vec p|^2}{3\omega^4 L^2}\left( 1+\cos^2(\omega L) \right)
	\label{eqn:IR_angular_response}
\end{equation}
This can be seen from formula \eqref{eqn:angresp} of Appendix~\ref{app:expansions}.
On the IR cut, all momenta with $|\vec p|>|\omega|$ contribute, and since $\mathcal F_{\rm IR}\to1$ at large $|\vec p|$, the integrand grows as $|\vec p|^4$ and the momentum integral diverges as the fifth power of the cutoff. The IR contribution is therefore UV divergent, and so is the large-arc contribution $\Gamma$ by the Cauchy identity \eqref{eqn:cauchy_omega}. 

We regulate this divergence with a spacetime smearing of the time delay, labelled by $\lambda$:
we replace $X(T)$ of \eqref{eqn:fractional_delay} by a smeared version
\begin{equation}
	\begin{aligned}
	X_\lambda(T)&=\frac1L\sum_{\alpha=\pm}
	\int_{\gamma_\alpha(T)}\rd\tau\int\rd^4x
	\, F_\lambda\!\left(x-\bar x_\alpha(\tau;T)\right)
	h_{\Sigma_n}(x)
	\end{aligned}
	\label{eqn:smeared_delay_new}
\end{equation}
The smearing $F_\lambda$ corresponds to a finite spatial and temporal resolution of the time-delay observable. Its spatial width is set by the width of the laser beam transverse to the arm and by the length of the photon wave packet along it. If we consider these as equal and denote the width by $\ell_\lambda$, the spatial smearing cuts off the momentum integral at $|\vec p|\sim1/\ell_\lambda$. In momentum space, the profile $F_\lambda$ multiplies the detector response
\eqref{eqn:response_compact} by
$
	W_\lambda(p)=|\widetilde F_\lambda(p)|^2
    $
so that
\begin{equation}
	\mathcal S^{(\lambda)}(\omega, \vec p) :=
	W_\lambda(\omega, \vec p)\,\mathcal S(\omega, \vec p)
	\label{eqn:smeared_S}
\end{equation}
We consider $W_\lambda$ only on the real axis, as a weight in the real-frequency integrals before the $\vec p$ integral. For the physical keyholes, we obtain $S_h^{(\lambda)}$, the spectrum $S_h$ \eqref{eqn:Shresolved} with the weight $W_\lambda$, i.e.\ with $\mathcal S^{(\lambda)}$. For the IR contour, we obtain
\begin{equation}
	S_{\rm IR}^{(\lambda)}(\omega)
	=\int_{s<0}\!\frac{\rd^3\vec p}{(2\pi)^3}\,
	W_\lambda(\omega,\vec p)\,\mathcal S_{\rm IR}(\omega,\vec p)
	\label{eqn:SIR_definition}
\end{equation}
where the $|\vec p|$ integral is again understood by analytic continuation, now at the IR singularity $|\vec p|=|\omega|$ at fixed $\omega$. The pole at $\omega=0$ remains, so $S_{\rm IR}^{(\lambda)}$ is defined only for $\omega\neq0$. Since Cauchy's theorem \eqref{eqn:cauchy_omega} holds at each $\vec p$ and the smearing acts linearly, this fixes the large-arc contribution $S_\Gamma^{(\lambda)}$ through
\begin{equation}
	\boxed{
		S_h^{(\lambda)}(\omega)
		+S_{\Gamma}^{(\lambda)}(\omega)
		+S_{\rm IR}^{(\lambda)}(\omega)
		=0
	}
	\label{eqn:cauchy_PSD}
\end{equation}

Let us now summarize the physical picture. The physical spectrum $S_h$ vanishes below the threshold $\omega=2m$, far above the typical frequency band of an interferometer. The analytic continuation into the complex frequency plane reveals two more contributions, $S_{\rm IR}$ and $S_\Gamma$. The IR contribution has support at low frequencies, including those typical of an interferometer, since it comes from spacelike momenta $|\omega|<|\vec p|$, and so the frequency is not bounded from below by the two-particle threshold. This translates to an equivalent statement in the time domain, where a low-frequency spectrum corresponds to long-time correlations. However, the physical correlator $C(T)$ has no component that varies on time scales longer than $1/2m$. This tension is resolved by Cauchy's theorem. Below the threshold, the identity above reduces to $S_\Gamma=-S_{\rm IR}$. In the time domain, we can define $C_{\rm IR}(T)$ and $C_\Gamma(T)$ as the Fourier transforms of $S_{\rm IR}$ and $S_\Gamma$ respectively, and the statement above translates to
\begin{equation}
	C(T)=-C_{\rm IR}(T)-C_\Gamma(T)\xrightarrow{T\to\infty}0
	\label{eqn:cauchy_time}
\end{equation}
Thus the large-arc contribution exactly cancels the long-time correlations of the IR contribution. More precisely, the late-time behavior of $C(T)$ is fixed by the onset of the spectrum at the threshold at $2m$. For $T\gg L$ and $T\gg1/m$, we find the falloff to be
\begin{equation}
	C(T)\simeq\frac{\kappa^4}{32768\pi^3mL^2}\,\Big[1-\cos(4mL)\Big]\frac{\sin(2mT)}{T^3}
	\label{eqn:C_late}
\end{equation}
as detailed in Appendix~\ref{app:late_time}. The correlator oscillates at the threshold frequency $2m$ and decays as $T^{-3}$, leaving no long-time correlations.

Refs.~\cite{Afshordi:2015iza,Afshordi:2017scc,Afshordi:2019xbz} by one of the authors of this work proposed that the large-arc contribution can be neglected, and thus $S_{\rm IR}$ becomes a physical source of low-frequency noise. This leads to a spectrum that scales as $\kappa^4m^5/\omega^2$ based on Ref.~\cite{Afshordi:2019xbz}, which is comparable to the observed noise in LIGO. However, our analysis shows that the threshold of $S_h$ is exact, and thus $S_\Gamma$ cannot be neglected since it is precisely what cancels $S_{\rm IR}$. Nevertheless, $S_{\rm IR}$ remains relevant for phenomenological comparison, and we leave its detailed evaluation to future work.

\section{Time-delay and random walk}
\label{sec:random_walk}
The previous section shows that a free massive field does not produce low-frequency noise, which would otherwise be a long-time correlation effect. A different way for microscopic fluctuations to become observable is accumulation with the length $L$ of the interferometer arm. This possibility has already been discussed with different motivations \cite{Amelino-Camelia:1999vks,Hogan:2010zs,Verlinde:2019xfb}. 

In a random walk, kicks that average to zero add up, and the mean-square displacement grows linearly in time. In this section, we contrast the time delay with a random walk showing that the time delay spectrum has the same structure, with the arm length as the accumulation parameter. However, we find that the accumulation is cancelled by the curvature factor $(\sigma_n^2)^2$, and so the noise does not grow with $L$. There is, however, one notable exception.

Consider the displacement $\Delta x$ of a particle at time $t$ following a random walk with instantaneous velocity $v(t)$ as a stochastic process with zero mean $\langle v(t) \rangle = 0$:
\begin{equation}
	\Delta x(t) = \int_{0}^t \rd t' \, v(t')
\end{equation}
The mean-square displacement is
\begin{equation}
	\langle \Delta x(t)^2\rangle = 
	\int_{0}^t \rd t' \int_{0}^t \rd t'' \, C_v(t'-t'')
\end{equation}
where $C_v(t'-t'') := \langle v(t')v(t'')\rangle$ is the velocity correlator.
Using
\begin{equation}
	v(t) = \int \frac{\rd \Omega}{2\pi} e^{i\Omega t} \tilde{v}(\Omega)
\end{equation}
we can write
\begin{equation}
	\langle \Delta x(t)^2\rangle = 
	\int \frac{\rd \Omega}{2\pi} \tilde C_v(\Omega)
	\bigg| \int_{0}^t \rd t'	e^{i\Omega t'} \bigg|^2
	\label{eqn:rw_spectral}
\end{equation}
for a stationary state. The kernel takes the form
\begin{equation}
	\bigg| \int_{0}^t \rd t'	e^{i\Omega t'} \bigg|^2 = 
	\frac{4}{\Omega^2}
	\sin^2 \left( \frac{\Omega t}{2}\right)
	\label{eqn:rw_kernel}
\end{equation}
In the large-time limit $t \to \infty$ we have
\begin{equation}
	\frac1t\,\frac{4}{\Omega^2}
	\sin^2 \left( \frac{\Omega t}{2}\right)
	\xrightarrow{\;t\to\infty\;}
	2\pi \, \delta(\Omega)
\end{equation}
and therefore
\begin{equation}
	\frac1{t}\langle \Delta x(t)^2\rangle 
	\xrightarrow{\;t\to\infty\;}  \tilde C_v(0)
	\label{eqn:rw_msd}
\end{equation}
This is the standard random walk accumulation argument. Even though the velocity kicks average out, $\langle v(t)\rangle = 0$, the fluctuations accumulate, resulting in a mean-square displacement that grows linearly with $t$ provided that the zero-frequency part of the spectrum does not vanish $\tilde C_v(0) \neq 0$. 

If we now suppose that  $v$ is the time derivative of a stochastic process, i.e $v=\rd\xi/\rd t$  where $\xi$ is stationary stochastic variable of finite variance,
then $\tilde C_v(0)=0$ and $\langle\Delta x(t)^2\rangle$ stays bounded.  To see this, we use that $\tilde v(\Omega) = i\Omega \, \tilde \xi(\Omega)$ and thus
\begin{equation}
	\langle \Delta x(t)^2\rangle =  4
	\int \frac{\rd \Omega}{2\pi} \tilde C_\xi(\Omega)
	\sin^2 \left( \frac{\Omega t}{2}\right)
\end{equation}
where $\tilde C_\xi(\Omega):= \int \frac{\rd \Omega'}{2\pi}\langle\tilde
\xi(\Omega)\tilde \xi(\Omega')\rangle$.  We see that
\begin{equation}
	\tilde C_v(\Omega)=\Omega^2\tilde C_\xi(\Omega)
	\label{eqn:rw_derivative}
\end{equation}
cancels the pole of
\eqref{eqn:rw_kernel}, and
\begin{equation}
		\langle \Delta x(t)^2\rangle
	=2\left[C_\xi(0)-C_\xi(t)\right]
	\label{eqn:rw_bounded}
\end{equation}
which is bounded.  Indeed, the displacement $\Delta x(t)=\xi(t)-\xi(0)$ trivially depends only on the endpoints.

We now show that this random-walk argument has a close analogue in the time-delay
observable $\delta\tau$ of \eqref{eqn:fractional_delay}, then ask which of the
two cases it realizes: the one with accumulation, or the one without.  Recall
from \eqref{eqn:length_PSD} and \eqref{eqn:Sh} that the PSD of the arm-length
fluctuation is 
\begin{equation}
	\begin{aligned}
	S_L(\omega) &= L^2 S_h(\omega) =\frac{\kappa^4}{10240\pi}
	\int\frac{\rd^3\vec p}{(2\pi)^3}\,\\
	&\quad\times|\mathcal A_L(\omega, \vec p)|^2
	(\sigma_n^2(\omega, \vec p))^2
	\mathcal F\!\left(\tfrac{s}{4m^2}\right)
	\end{aligned}
	\label{eqn:PSD2}
\end{equation}
with 
$\mathcal A_L$ from \eqref{eqn:amplitude}.
Taking the modulus square, we get
\begin{align}
	|\mathcal A_L(p)|^2 &=
	\frac{4}{(p\cdot \ell_+)^2}
	\operatorname{sin}^2\!\left(\frac{L p\cdot\ell_+}{2}\right)
	\label{eqn:amplitude_sq} \\
								 &+
	\frac{4}{(p\cdot \ell_-)^2}
	\operatorname{sin}^2\!\left(\frac{L p\cdot\ell_-}{2}\right)
	\nonumber\\
	&+
	\frac{8}{(p\cdot \ell_+)(p\cdot \ell_-)}
	\operatorname{sin}\!\left(\frac{L p\cdot\ell_+}{2}\right)
	\nonumber\\
	&\quad\times
	\operatorname{sin}\!\left(\frac{L p\cdot\ell_-}{2}\right)
	\cos(Lp\cdot t) \nonumber
\end{align}
We can see that this formula is the analogue of \eqref{eqn:rw_kernel}: the frequency $\Omega$ is replaced by the inner products $p\cdot \ell_\pm$, which project the momentum onto the null ray, and the time $t$ is replaced by the arm length $L$. Table~\ref{tab:rw_dictionary} collects the dictionary. In other words, the time-delay observable has a clear translation to the language of the random walk model. The large-time behavior in the random walk model translates to the large arm length limit where for example the first term from $|\mathcal A_L|^2$ becomes
\begin{equation}
	\frac1L\,\frac{4}{(p\cdot \ell_+)^2}
	\operatorname{sin}^2\!\left(\frac{L p\cdot\ell_+}{2}\right)
	\xrightarrow{\;L\to\infty\;}
	2\pi  \, \delta (p\cdot \ell_+)
	\label{eqn:delta_L}
\end{equation}
The  beam-splitter position $x_B$
 cancels upon
taking the modulus squared, and the $p\cdot \ell_+ = 0$ surface is precisely
the one where the phase factor $e^{-ip\cdot \bar x_\alpha(\tau;0)}$ is unity,
so that the phase along the ray adds up coherently. The main question is whether
this analogy translates into a physical accumulation of the noise with the arm
length $L$.
\begin{table}[!htbp]
\centering
\renewcommand{\arraystretch}{1.3}
\begin{tabular}{|@{\quad}r@{\quad}c@{\quad}l@{\quad}|}
	\hline
	Random walk & & Time delay\\
	\hline
	$\Delta x(t)$ & $\longleftrightarrow$ & $\delta\tau(T)$\\
	$t$ & $\longleftrightarrow$ & $L$\\
	$\Omega$ & $\longleftrightarrow$ & $p\cdot\ell_\pm$\\
	$\langle\Delta x(t)^2\rangle$ & $\longleftrightarrow$ & $S_L(\omega)$\\
	\hline
\end{tabular}
\caption{Dictionary between the random walk and the time delay at fixed
frequency $\omega$.}
\label{tab:rw_dictionary}
\end{table}

The $(\sigma_n^2)^2$ factor in \eqref{eqn:PSD2} is 
\begin{equation}
	(\sigma_n^2)^2 
	= \frac{(p\cdot \ell_+)^2 (p\cdot \ell_-)^2}{(p\cdot t)^4}
\end{equation}
This factor comes from the $\tilde R_{tntn}$ contraction of the Riemann tensor from \eqref{eqn:Riemanncontr}. Note that while the accumulation would occur on the $p \cdot \ell_\pm = 0$ surface, the factor $\sigma_n^2$ precisely suppresses the noise power to zero on that surface. As a result, the zeros cancel the $(p\cdot \ell_\pm)^{-1}$ poles of
\eqref{eqn:amplitude_sq}:
\begin{equation}
	\lim_{p\cdot\ell_\pm\to0}|\mathcal A_L|^2(\sigma_n^2)^2=0
	\label{eqn:surface_limit}
\end{equation}
provided $p\cdot t = -\omega \neq 0$.

This suppression is also a consequence of gauge invariance. Demanding that the vector $\sigma_n^a$ lies in the $t$--$n$ plane and satisfies $\sigma_n\cdot p = 0$ fixes it to the form \eqref{eqn:sigman} up to an overall factor and its norm $\sigma_n^2\propto(p\cdot\ell_+)(p\cdot\ell_-)$ thus necessarily vanishes on the surface $p\cdot \ell_\pm = 0$.  It is therefore a kinematical property of the observable.

This is the analogue of the derivative case \eqref{eqn:rw_derivative}.
The correlator of the curvature
$\widetilde R_{tntn}=(p\cdot t)^2\tilde h_{\Sigma_n}$ is proportional to
$(p\cdot\ell_+)^2(p\cdot\ell_-)^2$, one derivative along each null ray.
On each leg, the corresponding factor plays the role of $\Omega^2$.
Whether it translates into an
absence of random-walk-like accumulation depends on the dynamics  and on the
state. For the massive free field, $|\vec p| \leq \sqrt{\omega^2 - (2m)^2}$, and
thus $p\cdot \ell_\pm = -\omega \pm \vec p \cdot \vec n$ never vanishes,
so the support of the delta function in \eqref{eqn:delta_L} is never reached.
For massless fields, as considered in Ref.~\cite{Freidel:2026hed}, the
accumulating regime $p\cdot \ell_\pm = 0$ is reached for momentum modes with
$|\vec p| = \omega$ collinear with the arm, $\vec p \cdot \vec n = \pm|\vec p|$,
but then the suppression \eqref{eqn:surface_limit} annihilates its
contribution. 
Therefore, in both cases, there is no random-walk accumulation: at
fixed $\omega$, the noise power $S_L(\omega)$ does not grow with the arm
length as $L\to\infty$.

A notable exception is the thermal state of gravitons, considered in Sec.~III\,B of Ref.~\cite{Freidel:2026hed}. For all $\omega>0$, the argument above applies to the thermal state as well as to the vacuum, and the spectrum does not grow in the $L\to\infty$ limit.  At $\omega=0$, the two differ.  The graviton vacuum spectrum vanishes as $\omega\to0$, whereas the thermal occupation factor $n_\beta(\omega)=(e^{\beta\omega}-1)^{-1}$ diverges there and compensates this zero.  The result is a finite noise power at zero frequency that grows quadratically with the arm length, 
\begin{equation}
	S_L^{(\beta)}(\omega\to0)\sim \kappa^2L^2/\beta.
\end{equation}

Overall, the analogy between random-walk accumulation and the fluctuations of the time delay makes a crucial question precise.  If spacetime fluctuates at microscopic scales, is there an observable whose sensitivity is not limited by the UV scale, but which instead keeps a memory of the microscopic fluctuations and accumulates them over macroscopic distances so they may become observable?  For the time delay of a null ray in a fluctuating quantum geometry, the question can be posed precisely and its mathematical answer is now clear: the accumulation is removed by a suppression factor that is entirely kinematical and protected by gauge invariance.  Physically, however, the picture suggested by this analogy requires a deeper understanding of the interplay of small and large scales in such observables, which we leave for future work.

\section{Conclusion and future prospects}
\label{sec:discussion}

In this work, we studied the strain spectral density of the photon time delay fluctuations due to the backreaction of a massive scalar field. By construction, this observable is related to the stationary stochastic noise measured in laser interferometers. We first reviewed the construction of the time delay observable and expressed its strain spectral density in terms of a generic metric correlation function. Then we set up the framework for the metric perturbations created by the backreaction of stress-tensor fluctuations. Both steps build on previous work by the authors \cite{Freidel:2026hed, Afshordi:2015iza, Afshordi:2017scc, Afshordi:2019xbz}.

We then introduced the spectral densities that represent the stress-energy correlations of a massive field and analyzed the resulting time delay spectrum. The physical implication is clear. Both spectral densities $\rho_0$ and $\rho_2$, and thus the stress-energy correlator, are supported only on invariant masses of at least $2m$ for a particle of mass $m$. The time delay spectrum at the interferometer frequency $\omega$ receives contributions from the metric fluctuations with four-momentum $p^a=(\omega,\vec p)$, integrated over the spatial momentum $\vec p$. Thus the two-particle threshold of the correlator translates into a threshold in the interferometer frequency, $\omega\geq2m$. In other words, a free massive field generates metric noise only above twice its Compton frequency. As shown in \eqref{eqn:threshold_frequency}, this is far above the frequency band of realistic interferometers. Moreover, above this threshold, the mass does not enhance the noise either, it instead approaches the massless limit $m\to 0$ from below in the large frequency limit. 

Interestingly, earlier works \cite{Afshordi:2015iza, Afshordi:2017scc, Afshordi:2019xbz} by one of the authors noticed an additional structure in the stress-energy correlator of massive fields. Besides the two-particle threshold, its analytic continuation has an infrared singularity that is enhanced by the mass. This allows one to establish a Cauchy identity in the complex frequency plane, which relates the physical spectrum to two further contributions: one from the infrared singularity and one from the arcs at large complex frequencies. These works proposed that the large-arc contribution can be neglected, and thus the infrared contribution becomes a physical source of low-frequency noise.  While it has the same suppressive scaling with the Planck length as the usual effective field theory results, it is enhanced by the fifth power of the mass, which makes it comparable to the observed excess noise in LIGO \cite{Afshordi:2019xbz}.

Our analysis shows which parts of this picture are robust. The two-particle threshold of the physical spectrum as well as the analytic continuation and the Cauchy identity are exact results. Together they imply that the large-arc contribution cancels the infrared contribution below the threshold, and thus the infrared contribution is not by itself a prediction of the free-field calculation, and promoting it to a physical prediction requires an argument beyond the standard effective field theory techniques. However, this does not settle its physical significance. It is remarkable that a standard effective field theory calculation contains a contribution whose magnitude is this close to the observed noise. Whether this hints at new physics remains an open question, and it calls for a deeper understanding of the stress-energy backreaction on the spacetime metric and of its possible consequences at low energies.

For future directions, we consider the interferometer noise as a phenomenological window into the infrared structure of the gravitational vacuum. The main question this raises is whether there exists a calculation of the time-delay observable in which a coupling to ultraviolet effects alters the infrared signature, and what mechanism governs this coupling. There are several directions to explore. In our setting, we only considered the perturbative backreaction of a free theory, which treats the spacetime perturbations and the matter vacuum fluctuations as a system and its environment, with the backreaction acting in one direction only. However, the full theory treats matter and spacetime on an equal footing, and this calls for a fully quantum non-perturbative description of the coupled system, which remains to be worked out. On the other hand, the time-delay observable itself needs to be understood more deeply. For example, we restricted ourselves to a single-arm interferometer model. While we do not expect this restriction to change the result qualitatively for the backreaction model considered here, considering a more realistic two-arm interferometer setup might give a distinct result in a model with infrared-ultraviolet mixing. Furthermore, it would also be important to understand the behavior of the observable with a dynamical preferred frame.

% keep the two unnumbered sections below out of the table of contents
\makeatletter\let\savedaddcontentsline\addcontentsline\let\addcontentsline\@gobblethree\makeatother

\section*{Acknowledgement}
Robin would like to thank Francesco Del Porro, Flaminia Giacomini, Emanuele Panella, \symbol{"83}aslav Brukner, Lin-Qing Chen, Peter Asenbaum, Federico Piazza, Samuel Ramos, Lisa Mickel and Pietro Pellecchia for the interesting discussions on related topics during the course of this work.
This research was in part supported by Natural Sciences and Engineering Research Council of Canada (NSERC) and Perimeter Institute for Theoretical Physics. 
This work is supported by the Simons Collaboration on Celestial Holography. Research at Perimeter Institute is supported by the Government of Canada through the Department of Innovation, Science and Economic Development and by the Province of Ontario through the Ministry of Colleges and Universities. GG acknowledges support  by the Conselho Nacional de Desenvolvimento
Cient\'ifico e Tecnol\'ogico (CNPq) as well as
the Funda\c{c}\~ao de Amparo \`a Pesquisa do Estado do Rio de Janeiro (FAPERJ). Gero also wishes to thank Perimeter Institute for hospitality.

\section*{AI Use Disclosure}
The AI assistants Claude and ChatGPT were used for analytic and numerical checks, literature search, and the editing of text and figures. All results and conclusions are those of the authors, who take full responsibility for the final manuscript.

\let\addcontentsline\savedaddcontentsline % back to normal table-of-contents entries

\onecolumngrid

\newpage
\appendix
\section{Expansions of the spectrum}
\label{app:expansions}

In this appendix, we derive the expansion of the physical strain spectrum around the threshold at $\omega = 2m$ and at high frequencies $\omega \gg 2m$. Both start from the angular average of the detector factor $(\sigma_n^2)^2 R_L$. 

We write the momentum-space measure as $\rd^3\vec p=|\vec p|^2\,\rd|\vec p|\,\rd\Omega_{\vec p}$. Choosing the interferometer arm vector $\vec n$ as the polar axis, the integrand of $S_h$ from \eqref{eqn:Sh} depends on the direction of $\vec p$ only through $u:=\vec p\cdot\vec n/|\vec p|$, with $\sigma_n^2=(\omega^2-|\vec p|^2u^2)/\omega^2$ from \eqref{eqn:sigman2}. We can thus write
\begin{equation}
	(\sigma_n^2)^2R_L=\frac{4}{\omega^4L^2}\Big[
	\omega^2\sin^2(\omega L)
	+|\vec p|^2u^2\big(1+\cos^2(\omega L)\big)
	-2|\vec p|^2u^2\cos(\omega L)\cos(|\vec p|Lu)
	-2\omega|\vec p|u\sin(\omega L)\sin(|\vec p|Lu)\Big]
\end{equation}
Due to the azimuthal symmetry, the angular average is just
\begin{equation}
	\frac{1}{4\pi}\int\rd\Omega_{\vec p} = \frac12\int_{-1}^{1}\rd u
\end{equation}
and it can be evaluated exactly as
\begin{equation}
	\begin{aligned}
	\big\langle(\sigma_n^2)^2R_L\big\rangle_\Omega
	&\equiv\int\frac{\rd\Omega_{\vec p}}{4\pi}\,
	\big[\sigma_n^2(\omega,\vec p)\big]^2R_L(\omega,\vec p)\\
	&=\frac{4}{\omega^4L^2}\bigg\{
	\frac{1+\cos^2(\omega L)}{3}|\vec p|^2+\omega^2\sin^2(\omega L)
	-\frac{2\cos(\omega L)}{L}\,|\vec p|\sin(|\vec p|L)\\
	&\qquad\qquad\quad
	+\Big[\frac{2\omega\sin(\omega L)}{L}-\frac{4\cos(\omega L)}{L^2}\Big]
	\cos(|\vec p|L)
	+\Big[\frac{4\cos(\omega L)}{L^3}-\frac{2\omega\sin(\omega L)}{L^2}\Big]
	\frac{\sin(|\vec p|L)}{|\vec p|}\bigg\}
	\end{aligned}
	\label{eqn:angresp}
\end{equation}
With this, the spectrum becomes the radial integral
\begin{equation}
	S_h(\omega)=\frac{\kappa^4}{20480\pi^3}
	\int_0^{\sqrt{\omega^2-4m^2}}\rd|\vec p|\,|\vec p|^2\,
	\big\langle(\sigma_n^2)^2R_L\big\rangle_\Omega\,
	\mathcal F\!\left(\frac{\omega^2-|\vec p|^2}{4m^2}\right)
	\label{eqn:Sh_radial}
\end{equation}
We now take this formula and expand it near the threshold as well as for high frequencies.

\subsection{Near-threshold expansion}
\label{app:near_threshold}

Let us consider frequencies close to the threshold $\omega \gtrsim 2m$. In this case, the radial integration range $|\vec p| \in [0, \sqrt{\omega^2-4m^2}]$ is narrow, so it is useful to introduce the expansion parameter
\begin{equation}
	\zeta := \frac{\omega^2-4m^2}{4m^2} \simeq \frac{\omega-2m}{m}\ll1
	\label{eqn:near_eps}
\end{equation}
and we change the integration variable from $|\vec p|$ to
\begin{equation}
	y := \frac{s - 4m^2}{\omega^2-4m^2} = 1 - \frac{|\vec p|^2}{\omega^2 - 4m^2}
\end{equation}
which runs from $y=1$ at $\vec p=0$ to $y=0$ at the upper limit, independently of the frequency.
Inverting it gives $|\vec p| = 2m \sqrt{\zeta}\, \sqrt{1-y}$ so that the measure transforms as $|\vec p|^2 \rd |\vec p| = -4m^3 \zeta^{3/2} \sqrt{1-y} \,\rd y$ and we can write the radial integral \eqref{eqn:Sh_radial} as
\begin{equation}
	S_h(\omega)=\frac{\kappa^4\, 4m^3 }{20480\pi^3}
	\int_0^{1}\rd y\,\sqrt{1-y}\,
	\big\langle(\sigma_n^2)^2R_L\big\rangle_\Omega\,
	\mathcal \zeta^{3/2}F\!\left(1+ \zeta y\right)
	\label{eqn:Sh_y}
\end{equation}
which is still exact. Now expanding in $\zeta$, we find
\begin{equation}
	\zeta^{3/2}\mathcal F(1+\zeta y) \simeq \frac{5}{4} \zeta^2\sqrt{ y}
\end{equation}
This is of order $\zeta^2$ and it varies across the whole range, so it has to be kept under the integral.
Since the angular average $\big\langle(\sigma_n^2)^2R_L\big\rangle_\Omega$ from \eqref{eqn:angresp} does not depend on the mass, and its oscillation scale is only set by the arm length $L$, its expansion in $\zeta$ gives at leading order
\begin{equation}
	\big\langle(\sigma_n^2)^2R_L\big\rangle_\Omega = \frac{4\sin^2(\omega L)}{(\omega L)^2} + \cO(\zeta) 
\end{equation}
which is also the zero-momentum evaluation of the angular average. The remaining integral over $y$ is a pure number,
\begin{equation}
	\int_0^1 \rd y\, \sqrt{y(1-y)} = \frac{\pi}{8}
\end{equation}
Putting everything together, substituting $\zeta$ from \eqref{eqn:near_eps} and keeping only the leading order in $\omega$ around $2m$,  we find
\begin{equation}
	S_h(\omega)\simeq\frac{\kappa^4}{65536\pi^2L^2}\,
	\frac{(\omega-2m)^2}{m}\,
	\Big[1-\cos(4m L)\Big]
	\label{eqn:near_result}
\end{equation}
which is the expansion \eqref{eqn:nearThreshold} from the main text.

\subsection{High-frequency expansion}
\label{app:high_frequency}

We now consider the high-frequency limit $\omega\gg2m$. The last three terms in the angular average from \eqref{eqn:angresp} oscillate as functions of $|\vec p|$, and so they give contributions suppressed by powers of $1/(\omega L)$ for $\omega L\gg1$. Dropping these terms amounts to replacing the angular average by its non-oscillatory part,
\begin{equation}
	\int\frac{\rd\Omega_{\vec p}}{4\pi}\,
	\big[\sigma_n^2\big]^2R_L\Big|_{\rm no}
	=\frac{2}{(\omega L)^2}\bigg[\frac{|\vec p|^2}{\omega^2}
	\Big(1+\frac13\cos(2\omega L)\Big)+1-\cos(2\omega L)\bigg]
	\label{eqn:no}
\end{equation}
which depends on $|\vec p|$ only through
$|\vec p|^2$. For the radial integral, we change the integration variable from $|\vec p|$ to $s=\omega^2-|\vec p|^2$, with $|\vec p|\,\rd|\vec p|=-\rd s/2$. The spectrum
\eqref{eqn:Sh_radial} then becomes
\begin{equation}
	S_h(\omega)\simeq\frac{\kappa^4}{10240\pi^3\omega^2L^2}
	\bigg[\Big(1+\frac13\cos(2\omega L)\Big)\frac{\mathcal I_3(\omega)}{\omega^2}
	+\Big(1-\cos(2\omega L)\Big)\mathcal I_1(\omega)\bigg]
	\label{eqn:Sh_In}
\end{equation}
where the mass enters only through the integrals
\begin{equation}
	\mathcal I_n(\omega):=\frac12\int_{4m^2}^{\omega^2}\rd s\,(\omega^2-s)^{n/2}\,
	\mathcal F\!\left(\frac{s}{4m^2}\right),\qquad n=1,3
	\label{eqn:In}
\end{equation}
For $m=0$ we have $\mathcal F=1$ and $\mathcal I_n\big|_{m = 0} =\omega^{n+2}/(n+2)$, which gives the massless result \eqref{eqn:largeOmega_massless}.
To evaluate $\mathcal I_n$ for $m\neq 0$ in the $\omega \gg 2m$ regime, we introduce an intermediate scale $\Lambda$ such that $4m^2\ll\Lambda\ll\omega^2$. We use it to split the integral into two parts: one with $s<\Lambda$, where $s\ll\omega^2$, and one with $s>\Lambda$, where $s\gg4m^2$. In the first case, we can approximate $(\omega^2 - s)^{n/2} \to \omega^n$ and we keep $\mathcal F$ exact. We can then evaluate the integral with $\Lambda\gg4m^2$
\begin{equation}
	\frac{\omega^n}{2}\int_{4m^2}^{\Lambda}\rd s\,
	\mathcal F\!\left(\frac{s}{4m^2}\right)
	\simeq\omega^n\Big[\frac{\Lambda}{2}
	-\frac{5m^2}{3}\ln\frac{\Lambda}{m^2}+\frac{10m^2}{9}\Big]
	\label{eqn:In_lower}
\end{equation}
which still carries $\Lambda$-dependent terms.
In the other regime with $s\gg4m^2$, we keep the factor $(\omega^2 - s)^{n/2}$ exact, and approximate $\mathcal F$ close to its plateau at $1$ (see Fig.~\ref{fig:threshold_function}) as
\begin{equation}
	\mathcal F\!\left(\frac{s}{4m^2}\right)
	=1-\frac{10m^2}{3s}+O\!\left(\frac{m^4}{s^2}\right)
	\label{eqn:F_expansion}
\end{equation}
Here, we can evaluate the integral with $\Lambda\ll\omega^2$
\begin{equation}
	\frac12\int_{\Lambda}^{\omega^2}\rd s\,(\omega^2-s)^{n/2}
	\Big(1-\frac{10m^2}{3s}\Big)
	\simeq\frac{\omega^{n+2}}{n+2}-\omega^n\Big[\frac{\Lambda}{2}
	-\frac{5m^2}{3}\ln\frac{\Lambda}{4\omega^2}-c_nm^2\Big]
	\label{eqn:In_upper}
\end{equation}
with $c_1=10/3$ and $c_3=40/9$, and this
again carries $\Lambda$-dependent terms. Summing up the two integrals \eqref{eqn:In_lower} and \eqref{eqn:In_upper} in the two regimes, the $\Lambda$-dependent terms cancel at this order, and we can extract the high-frequency expansions of $\mathcal I_n$ for the two relevant $n=1,3$ cases as
\begin{equation}
	\begin{aligned}
	\mathcal I_1(\omega)&\simeq\frac{\omega^3}{3}-\frac{10}{3}m^2\omega
	\Big[\ln\frac{2\omega}{m}-\frac43\Big]\\
	\mathcal I_3(\omega)&\simeq\frac{\omega^5}{5}-\frac{10}{3}m^2\omega^3
	\Big[\ln\frac{2\omega}{m}-\frac53\Big]
	\end{aligned}
	\label{eqn:In_result}
\end{equation}
Inserting \eqref{eqn:In_result}
in \eqref{eqn:Sh_In} and collecting the terms with and without
$\cos(2\omega L)$ gives \eqref{eqn:largeOmega} from the main text.

\section{Late-time correlator}
\label{app:late_time}
In this appendix, we derive the late-time form of the time-delay correlator $C(T)$ from \eqref{eqn:Ctau}.
Since the spectrum is even and vanishes below the threshold, the correlator
is
\begin{equation}
	C(T)=\frac1\pi\int_{2m}^\infty\rd\omega\,\cos(\omega T)\,S_h(\omega)
	\label{eqn:C_threshold_integral}
\end{equation}
Above the threshold, $S_h$ is a smooth function of $\omega$, and its growth at
large $\omega$ only affects $C(T)$ at short times. At late times the cosine
oscillates rapidly, and the integral is dominated by the neighborhood of the
threshold $\omega=2m$, where the support of $S_h$ begins. We write
$\omega=2m+\nu$ and regulate the integral at large $\nu$ by $e^{-\epsilon\nu}$
with $\epsilon\to0^+$. Thus
\begin{equation}\label{Cint}
C(T)=\frac1\pi\,\operatorname{Re}\left[e^{2imT}\int_0^\infty\rd\nu\,
	e^{-\nu(\epsilon-iT)}\,S_h(2m+\nu)\right]
\end{equation}
According to the near-threshold expansion \eqref{eqn:near_result}, the
spectrum starts at second order in $\nu$, and we write
\begin{equation}
	S_h(2m+\nu)=\sum_{n=2}^\infty a_n\,\nu^n
	\label{eqn:Sh_series}
\end{equation}
Integrating term by term with
\begin{equation}
	\int_0^\infty\rd\nu\,\nu^n e^{-\nu(\epsilon-iT)}=\frac{\Gamma(n+1)}{(\epsilon-iT)^{n+1}}
\end{equation}
gives\footnote{We can also show that the $\nu$ integration curve in \eqref{Cint} can be rotated along the positive imaginary axis, for $T>2L$. This leads to the same final results.}
\begin{equation}
	C(T)=\frac1\pi\,\operatorname{Re}\left[e^{2imT}
	\sum_{n=2}^\infty\frac{\Gamma(n+1)\,a_n}{(\epsilon-iT)^{n+1}}\right]
	\label{eqn:C_series}
\end{equation}
so each power of $\nu$ gives one more power of $1/T$, and the late-time
behavior is fixed by the leading coefficient
\begin{equation}
	a_2=\frac{\kappa^4}{65536\pi^2mL^2}\,\Big[1-\cos(4mL)\Big]
\end{equation}
With $\epsilon\to0^+$, we have $\operatorname{Re}[e^{2imT}\,2/(-iT)^3]
=2\sin(2mT)/T^3$, and thus
\begin{equation}
	C(T)\simeq\frac{\kappa^4}{32768\pi^3mL^2}\,\Big[1-\cos(4mL)\Big]\frac{\sin(2mT)}{T^3}
\end{equation}
which is \eqref{eqn:C_late} in the main text.

\twocolumngrid

\bibliography{references}
\end{document}